\pdfoutput=1
\documentclass[journal,letterpaper]{IEEEtran}
\usepackage[T1]{fontenc}
\usepackage{amsmath,amssymb,graphicx,booktabs,array,tabularx,cite}
\usepackage{siunitx}
\usepackage{microtype}
\usepackage[hidelinks]{hyperref}

\newcommand{\sw}{\textsc{qickspin}}
\newcommand{\dg}[1]{\ensuremath{#1^{\circ}}}
\newcommand{\us}[1]{\SI{#1}{\micro\second}}
\newcommand{\wrap}{\operatorname{wrap}}

\newcolumntype{Y}{>{\raggedright\arraybackslash}X}
\newcommand{\longtop}{\renewcommand{\arraystretch}{1.14}\setlength{\tabcolsep}{3pt}\footnotesize}

\hypersetup{pdftitle={Phase-Coherent Multitone Microwave Generation for Quantum Control}}
\begin{document}

\title{Phase-Coherent Multitone Microwave\\Generation for Quantum Control}
\author{Shihao~Ru, Haifei~Wang, Jiakai~Chen, and Weibo~Gao%
\thanks{Shihao Ru and Weibo Gao are with the School of Electrical and Electronic Engineering, Nanyang Technological University, Singapore 639798, and the Centre for Quantum Technologies, Singapore (e-mail: shihao.ru@ntu.edu.sg and wbgao@ntu.edu.sg).}%
\thanks{Haifei Wang and Jiakai Chen are with the Centre for Quantum Technologies, Singapore.}}
\markboth{}{}
\maketitle
\raggedbottom

\begin{abstract}

Coherent excitation of multiple spin transitions depends on the amplitudes and relative phases of overlapping microwave fields. We present a microwave source that combines independently shaped tones on one output and controls their phase relative to a common time reference. After pilot correction, single-tone calibrations predicted the complex envelopes of five overlapping pulses and the second phase differences of equally spaced carrier triplets with root mean square errors of 0.682\% and \dg{0.342}, respectively. These phase combinations reject a common oscillator reset delay that shifts each carrier relative to the sequencer gate. From the sequencer and generator clock frequencies, we predict how the gate-referenced phases cluster after program reloads and suppress this variation by aligning the sequence start to the generator clock. Two distinct controllers sharing a frequency reference and trigger maintained a stable phase difference at 100~MHz and a subnanosecond mean timing offset across a single delay-compensated pulse train. In a Ramsey experiment on nitrogen-vacancy centers in diamond, the final pulse phase programmed by a single controller selected the spin quadrature read out via spin-dependent fluorescence.

\end{abstract}

\begin{IEEEkeywords}
Arbitrary waveform generation, digital frequency synthesis, microwave instrumentation, phase synchronization, quantum control.
\end{IEEEkeywords}

\section{Introduction}
\label{sec:intro}
\begingroup
\IEEEPARstart{E}{xperiments} in spin-based quantum information processing \cite{bradley2019register,abobeih2022logical} and quantum simulation \cite{georgescu2014simulation,randall2021dtc} often require several microwave tones with controlled amplitudes and relative phases to drive multiple transitions at once. For a single transition, the phase of a resonant drive sets the rotation axis in the rotating frame \cite{choi2020hamiltonian}. The phase of a final analysis pulse selects which component of spin coherence is converted into a population difference for readout. When two transitions share an initial state, the relative phase of simultaneous drives also selects which superposition couples to that initial state.\par
\endgroup

In a nitrogen-vacancy (NV) center in diamond \cite{doherty2013nv}, two resonant tones couple $m_s=0$ to a superposition of the $m_s=\pm1$ states. For equal coupling magnitudes, a $\pi$ phase shift on one tone selects the orthogonal superposition without changing the power in either tone. Double-quantum protocols in diamond \cite{barry2020rmp} and hexagonal boron nitride \cite{ru2026dq} use two-frequency excitation. In spin simulations, the amplitude ratio and relative phase can vary within a pulse \cite{liu2021ep,chen2022monopole,wang2025nonabelian}.

A multitone source must therefore preserve the programmed complex envelopes when the fields overlap. The phase reference depends on the operation. Simultaneous drives select a superposition through their relative phase, whereas a spin sequence synchronized to an external field requires a reproducible phase relative to that field.

\begin{figure*}[t]
\centering
\includegraphics[width=\textwidth]{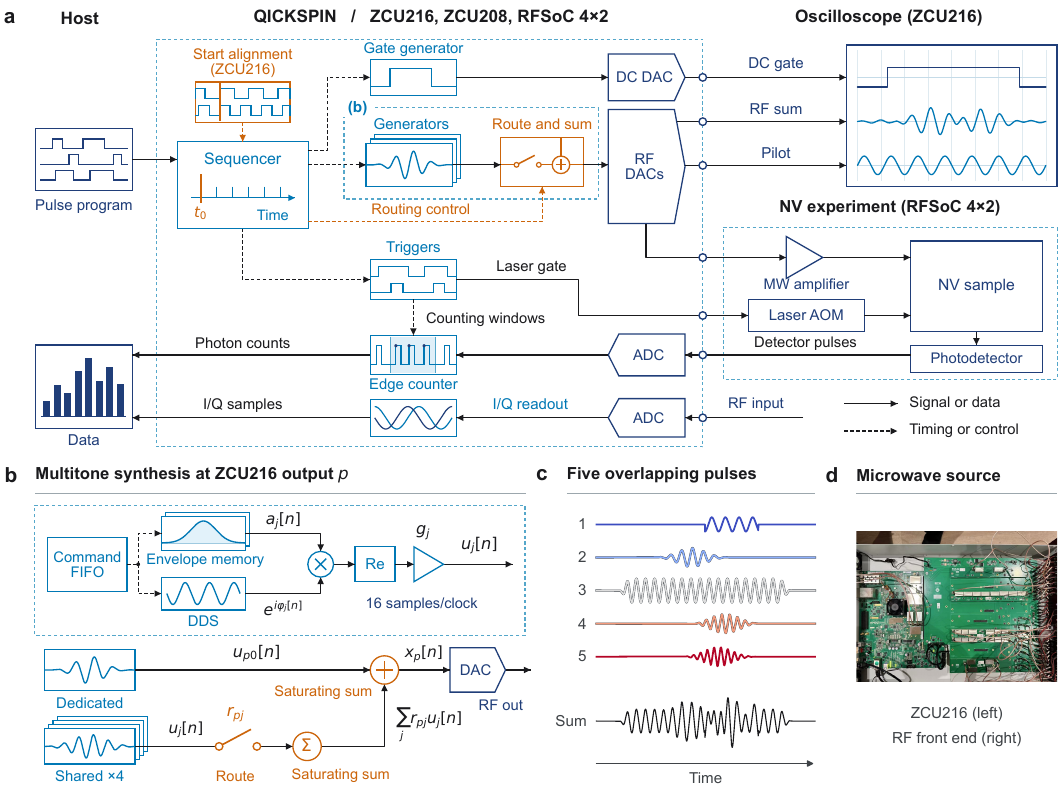}
\caption{Multitone generation and spin readout. Waveforms in (a) and (b) are schematic. (a) The sequencer sets the common time origin $t_0$. On the ZCU216, a pilot provides the timing reference for envelope measurements and a direct-current (DC) gate sets the phase reference for the first pulse. In the NV experiment, the RFSoC~4$\times$2 drives the microwave (MW) pulses and gates the laser through an acousto-optic modulator (AOM). Separate analog-to-digital converters (ADCs) digitize detector pulses for counting and radio-frequency (RF) signals for in-phase and quadrature (I/Q) readout. (b) The dedicated waveform $u_{p0}$ and selected shared waveforms $u_j$ sum to the DAC input $x_p$ in (\ref{eq:saturation}). (c) Five programmed waveforms in the order of Fig.~\ref{fig:tones} and their sum, with reduced carrier frequencies for illustration. (d) ZCU216 controller (left) and RF front end (right).}
\label{fig:system}
\end{figure*}

Programmable spectrometers \cite{qinPlatform} and CMOS integrated circuits \cite{nvchip} unify spin control with readout, while the QubiC quantum control system sums independently modulated drives at a single digital-to-analog converter (DAC) \cite{xu2021qubic}. Direct synthesis on radio-frequency system-on-chip (RFSoC) hardware extends this architecture with synchronized acquisition \cite{stefanazzi2022qick,ding2023qick,sqcars}, and the Quantum Instrumentation Control Kit (QICK) with its extensions adds photon counting, fine timing, and interboard links \cite{riendeau2023qickdawg,park2026kqos,marcenac2026subns,silva2025manarat,martin2026xcom}.

Standard QICK generators offer arbitrary shaping of one carrier or multiplexing of fixed-frequency tones without individual envelope shaping \cite{qickgenerators}. Independent shaping on a shared output poses an analog linearity test because intermodulation can make the amplitude of one tone depend on the phase of another even when their digital controls are independent.

Phase repeatability relative to an external gate hinges separately on oscillator reset timing. Even when QICK resets oscillators together \cite{ding2023qick} and AMD multi-tile synchronization (MTS) aligns converter latencies alongside system-reference (SYSREF) mixer resets \cite{amdpg269}, the generator clock edge that captures the reset command can still slip relative to the sequencer gate upon program reload.

To address both requirements, we developed \sw{}, a QICK extension that assigns each tone its own waveform generator on a common time base (Sec.~\ref{sec:comparison}). Perturbing one tone tests whether single-tone calibrations predict the combined analog output when envelopes overlap. Timing shifts common to all tones cancel in phase combinations extracted from the waveform, so comparing internal waveform phases against gate-referenced phases isolates oscillator reset jitter and ties it directly to the clock frequency ratio. Each measurement task therefore dictates its own phase reference, as shown below for interboard synchronization and spin readout.

\section{Microwave Synthesis Architecture}
\label{sec:architecture}

The field-programmable gate array (FPGA) sequencer sets a common time origin for pulse generation and acquisition [Fig.~\ref{fig:system}(a)]. On the ZCU216, start alignment fixes the sequence origin at the same point in the repeating multi-clock edge pattern (Sec.~\ref{sec:phase}). Each generator can reset its oscillator at a programmed time and let the phase advance until the next reset. The analog front end delivers the synthesized RF signals [Fig.~\ref{fig:system}(d)].

\begin{table}[t]
\caption{Timing and Waveform Generation in Three Multitone Configurations}
\label{tab:hardware}
\centering\longtop
\begin{tabular*}{\columnwidth}{@{\extracolsep{\fill}}lrrr@{}}
\toprule
Quantity & ZCU216 & ZCU208 & RFSoC~4$\times$2\\
\midrule
Sequencer (MHz) & 430.08 & 491.52 & 491.52\\
Generator (MHz) & 599.04 & 614.40 & 491.52\\
DAC sample rate (MS/s) & 9584.64 & 9830.4 & 7864.32\\
DAC outputs used & 4 & 4 & 2\\
Dedicated envelope duration ($\mu$s) & 1.71 & 6.67 & 8.33\\
Shared envelope duration ($\mu$s) & 1.71--6.84 & 1.67 & 4.17\\
Tones per output (max.) & 5 & 5 & 5\\
Independent generators & 8 & 8 & 6\\
\bottomrule
\end{tabular*}
\end{table}
\begin{figure*}[t]
\centering
\includegraphics[width=\textwidth]{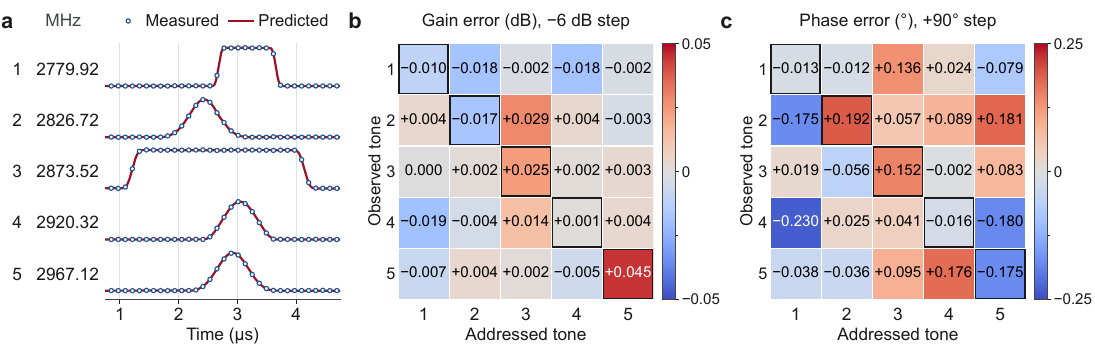}
\caption{Five-tone control on one output. (a) Measured envelope magnitudes at baseline and predictions from single-tone calibration. Each row is normalized to the calibrated peak of that tone. (b) Gain errors for a $-6$-dB step. (c) Phase errors for a $+90^\circ$ step. Each entry gives the mean error. Boxes mark the addressed tones. Blue and red indicate negative and positive errors, respectively.}
\label{fig:tones}
\end{figure*}

Each generator reads pulse commands from a first-in, first-out (FIFO) queue, sets the carrier frequency and phase of a direct digital synthesizer (DDS), and outputs 16 consecutive DAC samples per clock cycle [Fig.~\ref{fig:system}(b)], giving $f_s=16f_{\rm gen}$ on all three boards (Table~\ref{tab:hardware}). Increasing $f_s$ widens the first Nyquist zone to $f_s/2$ and shortens the pulse that fits in a fixed envelope memory.

A single stored waveform can encode several tones \cite{babenko}. In \sw{}, a separate generator for each tone allows its envelope or phase to change without recomputing the composite waveform. At DAC sample $n$, generator $j$ combines a normalized complex envelope $a_j[n]$ with a carrier of phase $\varphi_j[n]$. Taking the real part and applying gain $g_j$ gives $u_j[n]=g_j\mathrm{Re}\{a_j[n]e^{i\varphi_j[n]}\}$. On the ZCU216, each output $p$ has a dedicated generator with waveform $u_{p0}[n]$. Each output can also receive waveforms from any subset of the four shared generators [Fig.~\ref{fig:system}(b)]. Without clipping, the DAC input is
\begin{equation}
 x_p[n]=u_{p0}[n]+\sum_{j=1}^{4}r_{pj}u_j[n],
 \label{eq:saturation}
\end{equation}
where $r_{pj}=1$ if waveform $j$ is routed to $p$ and zero otherwise. Each shared generator feeds at most one output at a time. Eight independent generators thus serve four outputs, with up to five assigned to one output [Fig.~\ref{fig:system}(c)].

For unit-peak envelopes with dedicated gain $g_{p0}$, $|g_{p0}|+\sum_j r_{pj}|g_j|\leq 1$ prevents clipping of both the shared subtotal and the final sum for any carrier phases (Sec.~S1), while matched hardware paths and schedule offsets compensate fixed command latencies.

\section{Independent Multitone Synthesis and Spectral Performance}
\label{sec:tones}

Taking the linear superposition in (\ref{eq:saturation}) as our reference, we checked whether perturbing the gain or phase of one tone distorts the complex envelopes of the other active tones.

In a linear analog chain, individual single-tone calibrations should sum directly to reproduce the composite waveform when pulses overlap. We evaluated this additivity by combining five pulses with distinct envelope shapes at one ZCU216 output. The five carriers were centered at 2873.52~MHz with a spacing of 46.8~MHz. The five generators shared a sequence origin and reset their oscillators at their respective pulse starts [Fig.~\ref{fig:system}(c)]. Single-tone calibration fixed the complex gain and delay of each contribution to the sum [Fig.~\ref{fig:tones}(a)]. A pilot on a separate output corrected the time origin and time base for both the individual tone adjustments and the power sweep (Sec.~S6).

Demodulating the measured and predicted RF sums with a 250-ns Blackman window gives the complex envelopes $z_{rj}$ and $\hat z_{rj}$ for tone $j$ in record $r$. Each tone is evaluated over the window $W_j$ during which its unfiltered predicted magnitude exceeds half its peak $|A_j c_{rj}|$. Here $A_j$ is the calibrated complex peak and $c_{rj}$ the quantized command relative to baseline. For a set $\mathcal I$ of record--tone pairs, the normalized root mean square (rms) errors are
\begin{equation}
e_{rj}=\frac{\sqrt{\langle |z_{rj}-\hat z_{rj}|^2\rangle_{W_j}}}{|A_j c_{rj}|},\quad
E(\mathcal I)=\sqrt{\frac{1}{|\mathcal I|}\sum_{(r,j)\in\mathcal I} e_{rj}^2}.
\label{eq:fiveblock}
\end{equation}
\begin{figure}[!t]
\centering
\includegraphics[width=\columnwidth]{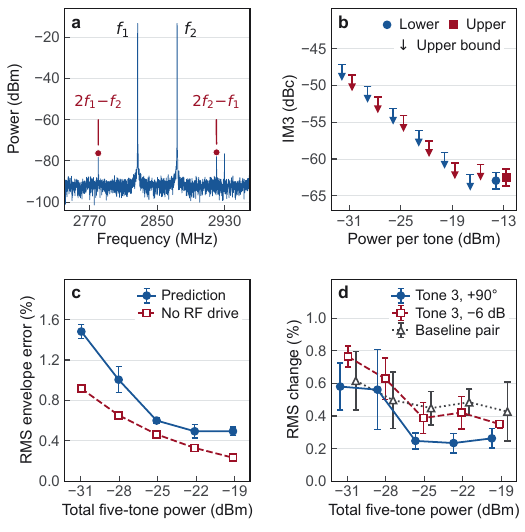}
\caption{Power dependence of ZCU216 RF output~1. Powers measured at the 50-$\Omega$ oscilloscope input include cable loss. (a) Two-tone spectrum at the highest drive, averaged in linear power. (b) Third-order intermodulation (IM3) products relative to their respective carriers, plotted against power per tone. Arrows denote empirical upper bounds. (c) Prediction error for five-tone baselines and undriven background versus total power averaged over \us{4}. We recalibrated at each power. (d) Fractional complex change of the four other tones when tone~3 is advanced by \dg{90} or attenuated by 6~dB. Baseline pairs indicate repeatability. Bars give the sample standard deviation of the product level in dBm over five records in (b) and of the plotted quantities across three blocks in (c,d). Symbols in (b,d) are displaced horizontally for clarity.}
\label{fig:power}
\end{figure}
At a baseline total power of $-25.09$~dBm, pooling the baseline and single-tone adjustment records gave $E=0.682\%$, with only the outer tones exceeding 1\% up to a maximum of 1.184\% (Sec.~S6). Although the five pulses overlap in time, their half-height windows $W_j$ remain mutually disjoint [Fig.~\ref{fig:tones}(a)], leaving spectral tails inside the 250-ns demodulation gate as the primary source of linear projection overlap.

Figure~\ref{fig:tones}(b),(c) compares the response of the addressed tone with those of the other four after attenuating one tone at a time by 6~dB or advancing its phase by \dg{90} relative to its interpolated baseline (Sec.~S6). The largest-magnitude mean errors on addressed tones were 0.045~dB and \dg{0.192}, versus maxima of 0.029~dB and \dg{0.230} on unaddressed tones.

Spectral tails inside a finite projection window can make one tone appear to shift another even in a linear sum. Advancing tone~1 by \dg{90} raised the apparent gain of tone~2 by 0.0234~dB in both measurement and linear prediction. By contrast, attenuating tone~3 by 6~dB raised measured tone-2 gain by 0.0289~dB versus less than 0.001~dB predicted, exceeding finite-window leakage while repeated baselines varied by 0.018~dB rms (Sec.~S6).

To test phase linearity across carriers independently of common trigger delay, we form second phase differences across adjacent tones. Any common delay adds a phase proportional to frequency and cancels between neighbors, leaving, for $j=2,3,4$ and projection phase $\epsilon_j$ over $W_j$ relative to prediction,
\[
  D_j=\wrap(\epsilon_{j-1}-2\epsilon_j+\epsilon_{j+1}).
\]
$D_j$ probes departures from a linear phase-frequency trend and gave \dg{0.342} pooled rms across the three overlapping triplets, which share tones and thus carry correlated errors (Fig.~S1).

The baseline envelope error decreased with increasing power and approached 0.5\% at the upper end of the sweep [Fig.~\ref{fig:power}(c)]. With a separate single-tone calibration at each power and no background subtraction, the mean $E$ fell from 1.48\% at $-30.95$~dBm to $(0.495\pm0.042)\%$ at $-19.13$~dBm (mean $\pm$ sample standard deviation).

At $-19.13$~dBm, stepping the phase or gain of the center tone changed the other four complex amplitudes by 0.263\% and 0.350\% rms [Fig.~\ref{fig:power}(d)], comparable to the 0.427\% rms variation between baselines (Sec.~S6).

With equally spaced carriers, third-order intermodulation products can fall on other driven frequencies. Driving only the adjacent carriers at 2826.72 and 2873.52~MHz isolates these products [Fig.~\ref{fig:power}(a),(b)]. Both products met the detection criterion (Sec.~S6) only at the highest power tested, $-13.31$~dBm per tone. The lower and upper products were $-62.95$ and $-62.51$~dBc, respectively.

\section{First-Pulse Phase Relative to the Sequencer Gate}
\label{sec:phase}
\begin{figure*}[t]
\centering
\includegraphics[width=\textwidth]{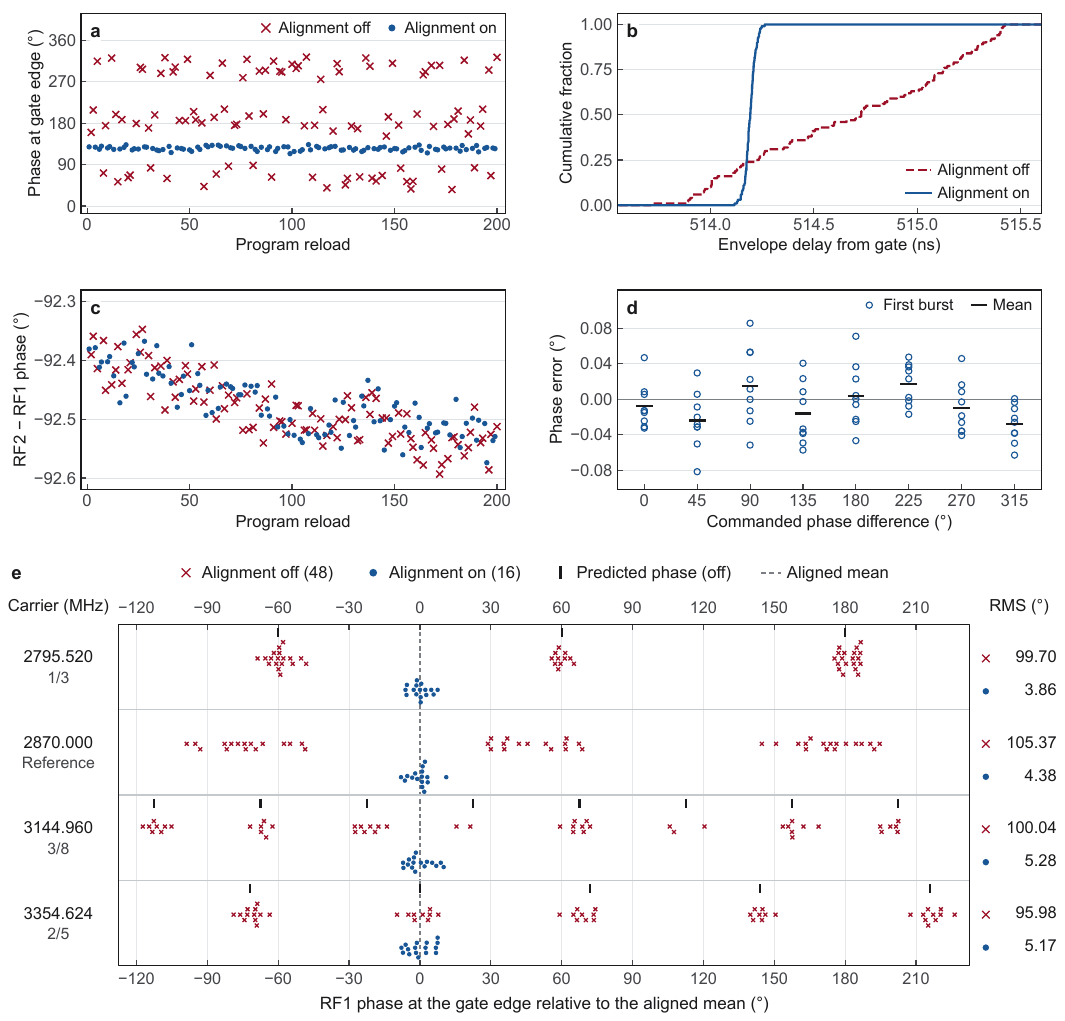}
\caption{First-pulse phase on two ZCU216 outputs (RF1 and RF2) after program reloads. At 2.87~GHz the three clusters in (a) disappear in the phase difference in (c) for the same reloads. (a) Fitted RF1 carrier phase extrapolated to the 50\% crossing of the rising gate edge. (b) Delay from that crossing to half height of the RF1 envelope. (c) RF2 minus RF1 for a programmed $+90^\circ$ difference, including the fixed path offset. (d) Phase difference errors at 2.87~GHz after subtracting a fixed path offset estimated from an initial phase sweep. Only subsequent measurements enter the errors. Bars show circular means. (e) Phase distributions at selected frequencies (Sec.~S4). Zero is the aligned circular mean. Black ticks predict the unaligned phases for opposite edge parities at the indicated ratios $f/(14f_{\mathrm{gen}})$. No phase offset is fitted to the unaligned data. Vertical offsets separate points. The rms values at right describe spreads about group means. Table~S4 gives deviations from the predicted directions.}
\label{fig:first}
\end{figure*}
\begin{figure}[!htb]
\centering
\includegraphics[width=\columnwidth]{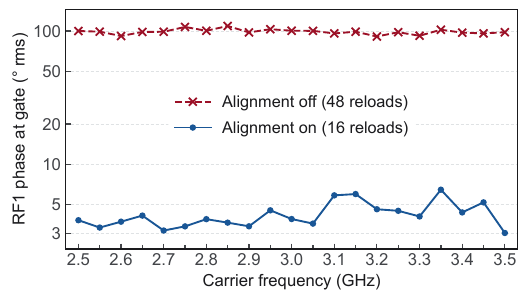}
\caption{Gate-referenced first-pulse phase on the ZCU216 across 2.50--3.50~GHz. Each point gives the wrapped rms spread of RF1 about the circular mean for that carrier and start setting (Sec.~S4).}
\label{fig:sweep}
\end{figure}
\begin{figure}[!t]
\centering
\includegraphics[width=\columnwidth]{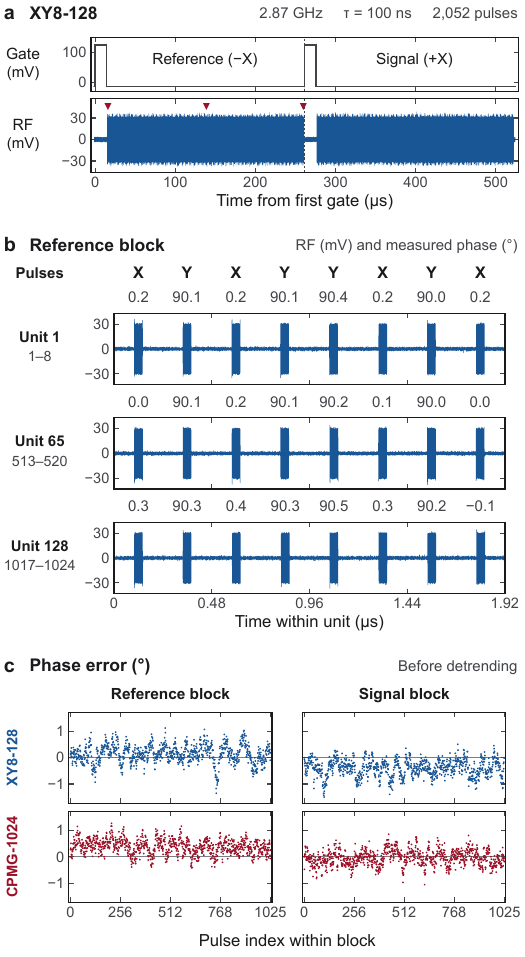}
\caption{Phase relative to the preparation pulse in each ZCU216 block at $\tau=100$~ns. (a) Gate and RF voltages in one acquisition. Blue bands contain individual pulses. Triangles mark the windows in (b). (b) XY8 units near the beginning, middle, and end of the reference block. Letters denote programmed axes and numbers give measured angles in degrees. (c) Phase errors in the paired XY8 and CPMG sequences, with a separate phase origin for each block and no detrending. Indices 0 and 1025 denote preparation and analysis.}
\label{fig:longtrain}
\end{figure}
\begin{figure}[!t]
\centering
\includegraphics[width=\columnwidth]{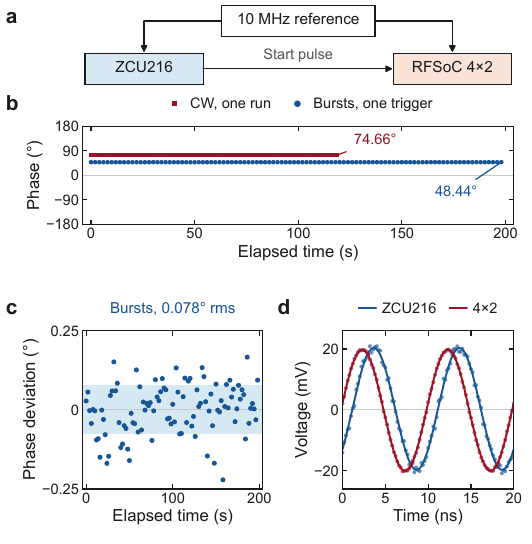}
\caption{Phase difference between the ZCU216 and the RFSoC~4$\times$2 at 100~MHz. (a) Shared 10-MHz reference and ZCU216 trigger. (b) Phase differences within a single triggered train and in a separate continuous-wave (CW) run. Labels give circular means. (c) Burst deviations from the mean with shading at $\pm1$ rms spread. (d) Steady-state voltages in the first burst and fundamental fits over \us{2}.}
\label{fig:timing}
\end{figure}

A small second phase difference error can coexist with a large shift of every carrier relative to the experimental timing reference. To measure this shift, we use the rising edge of the sequencer gate as a time reference. A reset delay $\Delta t_R$ relative to that edge shifts the phase of a carrier at frequency $f$ by $-2\pi f\Delta t_R$. For two carriers subject to the same delay,
\[
  \Delta(\phi_2-\phi_1)=-2\pi(f_2-f_1)\Delta t_R \pmod{2\pi}.
\]
The sensitivity of the relative phase to a common delay thus scales with the frequency separation. At equal frequencies, their difference cancels the common delay and provides a control for the gate-referenced measurement.

\subsection{Start Alignment and First-Pulse Phase}
In the five-tone measurement each oscillator reset at the start of its own pulse. Here we reset the oscillators of two equal-frequency outputs (RF1 and RF2) together before the first pulse and let them run continuously. After each program reload on the configured FPGA, we measured RF1 relative to the gate and RF2 relative to RF1 for the same pulses [Fig.~\ref{fig:first}(a),(c)].

Clocks locked to a common reference at rational frequency ratios have a repeating edge pattern. On the ZCU216, the 430.08-MHz sequencer, 599.04-MHz generator, and 307.2-MHz readout clocks repeat after
\begin{equation}
 T_{\mathrm{rep}}=\frac{28}{f_{\mathrm{seq}}}
 =\frac{39}{f_{\mathrm{gen}}}=\frac{20}{f_{\mathrm{ro}}}
 \simeq 65.10~\mathrm{ns}.
 \label{eq:resetcycle}
\end{equation}
Because the processor samples software starts at 215.04~MHz, half the sequencer rate, successive processor edges with fixed transfer latency reach every other sequencer edge and sample only 14 same-parity positions out of the 28 in (\ref{eq:resetcycle}).

With alignment enabled, a counter selects the same sequencer edge in each repeating clock pattern. The programmed reset delay is identical for both start settings (Sec.~S3).

To compare $K$ first-pulse phases $\phi_k$ (in radians) across reloads, we use the circular mean $\bar{\phi}=\arg\sum_k \exp(i\phi_k)$ and the wrapped rms spread
\begin{equation}
 \sigma_\phi=\left[\frac{1}{K}\sum_{k=1}^{K}
 \left(\arg\exp[i(\phi_k-\bar{\phi})]\right)^2\right]^{1/2}.
 \label{eq:phasespread}
\end{equation}

At 2.87~GHz we interleaved the two start settings, changing only the alignment. We extrapolated the fitted carrier phase of each first pulse to the half-height crossing of the rising gate edge (Sec.~S4).

Without alignment the first-pulse phase formed three clusters roughly \dg{120} apart. Alignment collapsed them into a single cluster centered at \dg{125.16}, between the unaligned centers at \dg{62.62} and \dg{184.70} [Fig.~\ref{fig:first}(a)]. The wrapped rms spread relative to the gate fell from \dg{101.13} to \dg{4.21} (95\% interval for the latter, \dg{3.61}--\dg{4.74}). The aligned spread of \dg{4.21} corresponds to 4.07~ps and includes uncertainty in locating the gate edge. For the same pulses, the rms spread of the delay between the gate and RF1 envelope half-height crossings fell from 498 to 26~ps [Fig.~\ref{fig:first}(b)].

The two RF outputs share a converter tile and a reset path. A common shift cancels in their phase difference [Fig.~\ref{fig:first}(c)]. Its rms spread changed little, from \dg{0.0563} to \dg{0.0497}, with a 95\% bootstrap interval for the reduction spanning zero (Table~S3). After correction for a fixed path offset, the measured phase difference tracked the programmed value with an rms error of \dg{0.034} in a separate phase sweep [Fig.~\ref{fig:first}(d)].

To test DAC-to-ADC synchronization in Fig.~\ref{fig:first}(a), a separate RF output fed the on-board loopback receiver, cutting its phase spread from \dg{98.75} to \dg{0.593} (Table~S3 and Fig.~S9).
\subsection{Phase Clustering and Repeatability Across Frequencies}
If the gate moves by $s$ sequencer cycles and the reset by $j$ generator cycles relative to an aligned start, (\ref{eq:resetcycle}) gives the change in reset delay,
\begin{equation}
 \Delta t_R = \frac{j}{f_{\rm gen}}-\frac{s}{f_{\rm seq}}
 = (28j-39s)\delta t,\quad \delta t=\frac{1}{28 f_{\rm gen}}.
 \label{eq:mfdelay}
\end{equation}
Writing $28j-39s=2n+\eta$ for integer $n$ separates starts of equal ($\eta=0$) and opposite ($\eta=1$) parity since 39 is odd. Modulo one generator period, the 14 accessible delays are spaced by $h=2\delta t=119.24$~ps (Sec.~S4), giving a total delay change of $(n+\eta/2)h$.

Referencing each phase to the aligned circular mean at that carrier and assuming no static bias between the two start paths yields the ideal unaligned phase at $fh=p/q$ in lowest terms as
\begin{equation}
 \theta_n=\wrap\!\left[-2\pi\left(n+\frac{\eta}{2}\right)\frac{p}{q}\right],
 \quad e^{\mathrm{i}q\theta_n}=(-1)^{p\eta},
 \label{eq:parity}
\end{equation}
where $\wrap$ returns angles in $[-\pi,\pi)$. Multiplying by $q$ eliminates the integer $n$ modulo one turn, leaving $q$ allowed directions separated by $2\pi/q$. When $p$ is odd, opposite parities displace these directions by $\pi/q$ and place zero midway between adjacent clusters, whereas even $p$ produces identical patterns for both parities. Which directions are resolved in practice depends on the delays sampled and the measurement spread.

At 2.87~GHz, $fh$ slightly exceeds $1/3$. Each step $h$ shifts the phase by $-123.2^\circ$, leaving a residual of \dg{9.6} in magnitude after three steps. This broadens the three clusters in Fig.~\ref{fig:first}(a). The nominal ratios in Fig.~\ref{fig:first}(e) test the predicted positions of the clusters. At 2795.520~MHz ($fh=1/3$), the rms deviation from the nearest predicted direction was \dg{4.21} for opposite start parities and \dg{56.74} for equal parities (Table~S4). At $3/8$ the data also favor opposite parities. In both cases the aligned phase lies near the midpoint between neighboring clusters. At $fh=2/5$, both parity models predict the aligned phase near a cluster center.

Start alignment suppresses variations in the reset delay itself and thus improves phase repeatability even when individual clusters are hard to resolve. The gate-referenced phase spread of RF1 decreased at every frequency tested from 2.50 to 3.50~GHz (Fig.~\ref{fig:sweep}), with the rms of the per-frequency spreads falling from \dg{98.99} to \dg{4.29}. In the phase difference between equal-frequency outputs, that common shift cancels and leaves the differential spread unchanged (Sec.~S4, Fig.~S4).

Because a reset delay shifts each carrier in proportion to frequency, a common delay jump alters single-tone and multitone phase observables differently. Splitting the reset delay change for tone $j$ into a shared offset and a per-tone residual, $\Delta t_{R,j}=\Delta t_c+\delta t_j$, yields the shift in any linear phase combination $\Phi=\sum_j m_j\phi_j$ with integer weights $m_j$ modulo $2\pi$ as
\begingroup
\begin{equation}
  \Delta\Phi=-2\pi\bigg(\Delta t_c\textstyle\sum_j m_j f_j+\sum_j m_j f_j\delta t_j\bigg).
\label{eq:combination}\end{equation}
\endgroup
This relation links both measurements directly because a gate-referenced carrier retains the common $\Delta t_c$ term, whereas an equally spaced triplet with weights $(1,-2,1)$ satisfies $\sum_j m_j f_j=0$. The second phase difference therefore remains sensitive to differential delays and waveform distortion even when changes in the common reset delay cancel out.

\begin{figure}[!t]
\centering
\includegraphics[width=\columnwidth]{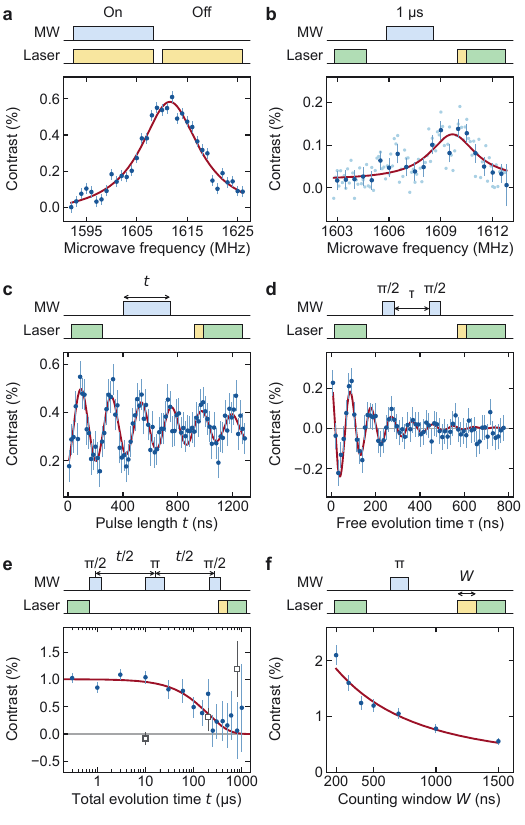}
\caption{NV ensemble measurements with one RFSoC~4$\times$2. Light blue, light green, and pale yellow indicate microwave (MW) pulses, laser pulses, and counting windows. Panels (b)--(f) show the signal sequences. Error bars give propagated counting uncertainties (one standard error, Sec.~S7). (a) Continuous-wave and (b) pulsed optically detected magnetic resonance with a \us{1} pulse in (b). Dark circles show inverse-variance averages for display. The fit uses the unbinned data. (c) Rabi oscillations at a carrier frequency of \SI{1607.806}{MHz}. (d) Ramsey fringes for a linear sweep of the second pulse phase versus free-evolution time. (e) Weighted means for the phase-cycled Hahn echo (circles) and the control without refocusing (squares). Time $t$ separates the centers of the two $\pi/2$ pulses. The curve is a joint exponential fit with zero baseline. (f) Contrast after a nominal $\pi$ pulse as a function of counting duration. Collection conditions changed between (b)--(d) and (a,e,f).}
\label{fig:nv}
\end{figure}

\section{Relative Phase Errors Within Long Pulse Trains}

\label{sec:trainsmain}

A common phase shift rotates all axes in a single-frequency train by the same angle. To test whether their relative orientations are preserved, we disabled start alignment on the ZCU216 and let the 2.87-GHz oscillator run continuously through 2052 pulses in two blocks after a single reset (Fig.~\ref{fig:longtrain}).

To avoid accumulating rounding errors, we schedule each pulse relative to the sequence origin. Rounding a start $t_i$ to $T_s\,\mathrm{round}(t_i/T_s)$ limits the scheduling error to half a sequencer period $T_s/2$, independent of train length (Sec.~S11).

Each block contained an $X$ preparation pulse, 1024 refocusing pulses, and an analysis pulse. The XY8 sequence \cite{gullion1990xy8} repeated the eight-axis pattern $XYXYYXYX$ 128 times (XY8-128). The Carr--Purcell--Meiboom--Gill (CPMG) sequence used the $Y$ axis for all 1024 refocusing pulses (CPMG-1024). For 40-ns refocusing pulses separated by a free interval $2\tau$, the start spacing is $40~\mathrm{ns}+2\tau$.

We compared the measured phase of each pulse relative to the preparation pulse in its block with the programmed axis angle. Without detrending, the mean rms error ranged from \dg{0.370} to \dg{0.548} across both sequences at $\tau=50$ and 100~ns. Even with an unaligned start, the relative phases tracked the changes in rotation axis throughout the train (Sec.~S11).

\section{Interboard Synchronization and Spin Readout}
\label{sec:application}
When drives span two controllers, spin coherence depends on the differential phase between boards rather than on a single-board trigger, whereas in a single-controller Ramsey sequence the pulses supply their own internal reference.

\subsection{Timing and Phase Between Controllers}
\label{sec:timing}

To compare phase stability within a pulse train with reproducibility across starts, we locked both the ZCU216 and the RFSoC~4$\times$2 to a shared 10-MHz clock reference. One trigger from the ZCU216 started both 100-MHz pulse trains [Fig.~\ref{fig:timing}(a)], with both boards resetting their oscillators consistently before every burst inside the triggered run while local start alignment remained disabled on the ZCU216.

Before compensation, the phase difference (RFSoC~4$\times$2 minus ZCU216) had a circular mean of \dg{48.44} and an rms spread of \dg{0.078} over the 198-s train [Fig.~\ref{fig:timing}(b)--(d)]. In a separate train after delay compensation, the arrival-time difference averaged $-0.281\pm0.030$~ns and the phase difference averaged $28.78^\circ\pm0.079^\circ$ (mean $\pm$ rms spread, Sec.~S15).

That in-train stability did not carry over to independent software starts, where the interboard phase difference scattered across restarts (mean resultant length 0.085, Sec.~S15) even with local start alignment enabled on the ZCU216.

\subsection{Optical Readout of a Nitrogen-Vacancy Ensemble}
\label{sec:nv}
\begin{table*}[!t]
\centering
\caption{Control Functions and Scope of Experimental Tests}
\label{tab:comparison}
\longtop
\setlength{\tabcolsep}{5pt}
\begin{tabularx}{\textwidth}{@{}>{\raggedright\arraybackslash}p{31mm}>{\raggedright\arraybackslash}p{67mm}Y@{}}
\toprule
\textbf{Control function} & \textbf{Published implementations} & \textbf{\sw{} design and measured behavior}\\
\midrule
Phase initialization & QICK resets oscillators together \cite{ding2023qick}. AMD MTS aligns tile latencies and SYSREF can reset converter mixers \cite{amdpg269}. & The clock ratio predicts the allowed reset delays. Fixing the sequence origin suppresses the resulting variation in phase relative to the gate.\\
\addlinespace[4pt]
Pulse shaping & QICK supports arbitrary single-tone envelopes. Its multiplexed generators combine fixed-frequency tones without individual envelope shaping \cite{qickgenerators}. & Dedicated and shared generators supply up to five tones to an output, each with independent envelope, phase, gain, and timing.\\
\addlinespace[4pt]
Tone summation & QubiC routes independently modulated signals to a common DAC for summation \cite{xu2021qubic}. & Single-tone calibrations predict the combined RF output. Comparing measured and predicted responses identifies responses that finite-window projection alone cannot explain.\\
\addlinespace[4pt]
Interboard timing & QubiC supports multiboard synchronization \cite{xu2023qubic2}. QICK boards linked through a network share synchronized program clocks, with measured timing skew at the RF outputs \cite{martin2026xcom}. & Two controllers share a reference and trigger. At 100~MHz the phase difference is stable within a triggered train but varies across independent software starts.\\
\bottomrule
\end{tabularx}
\end{table*}

A single RFSoC~4$\times$2 generated the microwave pulses, gated the laser, and counted photons for the single-transition measurements in Fig.~\ref{fig:nv}. We addressed an ensemble of NV centers in $^{12}$C-enriched diamond. A field of about 450~G along [111] placed the $m_s=0\leftrightarrow -1$ transition near 1.61~GHz.

We measured the optical contrast $C=2(R-S)/(R+S)$ from signal and reference counts $S$ and $R$. For the reference, we reversed the rotation axis of the final $\pi/2$ pulse in Ramsey and echo sequences and omitted the drive otherwise. The fitted Rabi frequency was \mbox{$4.55\pm0.05$~MHz} [Fig.~\ref{fig:nv}(c)].

In the Ramsey experiment, the phase of the second pulse selects the quadrature of spin coherence converted to a population difference [Fig.~\ref{fig:nv}(d)]. With the first pulse phase fixed, we varied the phase of the second pulse linearly with the free-evolution time $\tau$ at $2\pi\times12~\mathrm{MHz}$. Together with the carrier detuning, this phase ramp sets the fringe frequency. The fitted fringe frequency was $10.79\pm0.22$~MHz. Both frequency uncertainties are fit standard errors (Sec.~S7).

Figure~\ref{fig:nv}(e) shows the half-difference $E_{\mathrm{echo}}=(C_\pi-C_0)/2$ of contrasts for preparation phases $\pi$ and 0. A $\pi$ pulse midway between the two $\pi/2$ pulses refocuses the spins. At $t=\us{10}$, the weighted mean echo signal was $(1.04\pm0.12)\%$, compared with $(-0.08\pm0.12)\%$ without the refocusing pulse (Sec.~S7).

\section{Discussion and Conclusion}
\label{sec:comparison}

A common microwave port can carry independently programmed drives for several transitions, as summarized against published systems in Table~\ref{tab:comparison}. Within the power range and carrier spacing tested here, single-tone calibrations predicted the response of each drive after summation. The measurements also show why a stable phase difference between equal-frequency channels can give an incomplete account of coherence, since a reset-time shift leaves that difference unchanged while rotating all pulse axes relative to an external reference.

We also implemented single-port multitone synthesis on the ZCU208 and RFSoC~4$\times$2, with independently programmable envelopes, phases, and start times for each tone (Fig.~S11). As the number of drives grows, placing those with tight relative phase tolerances on one controller reduces sensitivity to interboard phase offsets, though sharing a port constrains peak voltage and intermodulation at the drive frequencies. Similar trade-offs govern superconducting processors, where a single feedline multiplexes multiple readout resonators \cite{heinsoo2018mux}. On a shared control line, independent envelope shaping [Fig.~\ref{fig:tones}(a), Fig.~S10(c),(d)] suppresses off-resonant excitation of neighboring qubits \cite{matsuda2026sep} at the price of longer stored waveforms (Table~S7). Memory depth limits both the number and duration of these shaped pulses, and the present ZCU216 build already occupies 90\% of available block memory across four outputs and eight generators (Tables~\ref{tab:hardware} and S1). For drives distributed across controllers, reusing a calibration after a restart requires a repeatable initial phase difference as well as phase stability within each train.

The phase combination that enters the spin dynamics determines which timing errors matter. In a double-quantum Ramsey protocol using the same two frequencies for preparation and readout \cite{hart2021dq}, a common reset delay changes the relative phase of the two tones in each pulse. If the delay is the same for both pulses, its contribution cancels when the readout phase is compared with the preparation phase [(\ref{eq:combination})]. The timing errors of interest are therefore changes in delay between stages and differences in delay between drives.

Extending the single-transition readout in Fig.~\ref{fig:nv}(d) to multilevel spins calls for control of the superposition coupled to the initial state. Figure~S13(e),(f) shows the electrical waveforms for a two-tone drive on one port and for independently modulated drives on separate ports. Combining these capabilities in a multilevel spin experiment would allow the amplitude ratio and relative phase to steer the coupled superposition at fixed total coupling strength \cite{chen2022monopole}. The relative phase of a subsequent two-tone pulse could then select the quadrature of the resulting coherence to read out.

\section*{Acknowledgment}
This work is supported by ASTAR (M24M8b0004), Singapore National Research Foundation (NRF-CRP30-2023-0003, NRF-CRP31-0001, NRF2023-ITC004-001 and NRF-MSG-2023-0002) and Singapore Ministry of Education Tier 2 Grant (MOE-T2EP50222-0018).

\section*{Data and Software Availability}
The QICKSPIN software, firmware, build scripts, and figure data and plotting code of this study are available from the corresponding author upon reasonable request.

\IEEEtriggeratref{14}

\end{document}


\begin{center}
{\large Supplementary Material}\\[4pt]
{\LARGE\bfseries Phase-Coherent Multitone Microwave\\[2pt] Generation for Quantum Control}\\[6pt]
{\large Shihao~Ru, Haifei~Wang, Jiakai~Chen, and Weibo~Gao}
\end{center}
{\small\noindent\textbf{Figs.~1--3.} Hardware limits (Sec.~\ref{sec:impl}) and multitone synthesis (Secs.~\ref{sec:extra} and \ref{sec:other-tones}).\\\textbf{Figs.~4 and 5.} Reset timing, first-pulse statistics, and phase references (Secs.~\ref{sec:reset}--\ref{sec:phases} and \ref{sec:eye}).\\\textbf{Figs.~6 and 7.} Pulse-train phase errors (rms with trend in Sec.~\ref{sec:longdetail}, detrended maxima in Sec.~\ref{sec:long}) and interboard delay and phase (Sec.~\ref{sec:other-timing}).\\\textbf{Fig.~8.} Spin readout (Sec.~\ref{sec:count}) and separate electrical tests of the drives (methods in Sec.~\ref{sec:shape}, results in Sec.~\ref{sec:other-drives}).\\\textbf{Phase combinations.} Five-tone errors (Fig.~\ref{fig:hardware}), four-carrier closure (Sec.~\ref{sec:phases}) and six drives (Sec.~\ref{sec:six}).\par}
\section{Waveform synthesis and five-tone phase relations}
\label{sec:impl}
On all three radio-frequency system-on-chip (RFSoC) boards, memory limits pulse duration at the full digital-to-analog converter (DAC) rate (Tables~I and~\ref{tab:hardware}). Routing one shared waveform to both outputs of the \four{} counts as one independent drive. Figure~\ref{fig:hardware} tests the phase relations of the five tones in Fig.~2 on the ZCU216.

\par\medskip\noindent
\begin{minipage}[c]{.535\linewidth}
\centering
\captionsetup{type=table}
\caption{Field-programmable gate array (FPGA) utilization and worst timing slack after routing.}
\label{tab:hardware}
\footnotesize\setlength{\tabcolsep}{2pt}\renewcommand{\arraystretch}{1.16}
\begin{tabular*}{\linewidth}{@{\extracolsep{\fill}}lrrr@{}}
\toprule
Quantity & ZCU216 & ZCU208 & \four{}\\
\midrule
Lookup tables (\%) & 41.51 & 33.73 & 37.44\\
Flip-flops (\%) & 35.98 & 29.27 & 29.32\\
Block memory (\%) & 90.19 & 88.75 & 84.58\\
Signal processing blocks (\%) & 49.74 & 30.45 & 34.06\\
Setup / hold slack (ps) & $33/7$ & $0/2$ & $2/4$\\
\bottomrule
\end{tabular*}
\end{minipage}\hfill
\begin{minipage}[c]{.448\linewidth}
\centering
\captionsetup{type=figure}
\includegraphics[width=\linewidth]{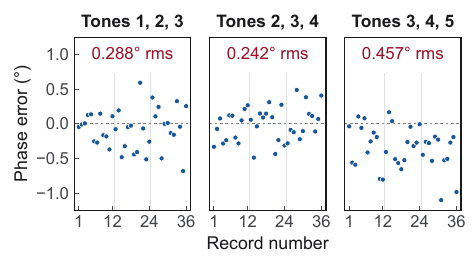}
\caption{Errors $D_j$ in the second phase differences. Lines separate 12-record blocks. Root mean square (rms) includes bias.}
\label{fig:hardware}
\end{minipage}\par\medskip

In standalone synthesis of a \four{} generator, reducing the envelope memory from 65\,536 to 32\,768 samples reduced the 36-kbit memory block count from 96 to 64. Both designs used 83 digital signal processing blocks.

Limiting the sum of absolute gains on each output to unity prevents clipping at every stage for unit-peak envelopes. The ZCU208 applies signed 16-bit saturation only to the final sum. The ZCU216 and the \four{} also saturate the subtotal of the four added waveforms.

For tone $j$ we projected the measured and predicted sums onto its filtered template over $W_j$ (Sec.~\ref{sec:extra}), obtaining $Z_j$ and $\widehat Z_j$. These windows can differ even within one record. In Fig.~2(a), $W_2$ and $W_4$ are disjoint. With $\epsilon_j=\arg(Z_j/\widehat Z_j)$, the second difference $D_j=\wrap(\epsilon_{j-1}-2\epsilon_j+\epsilon_{j+1})$ cancels any term $a+b f_j$ because $f_{j-1}-2f_j+f_{j+1}=0$. The three triplets share tones. Their rms errors were \dg{0.288}, \dg{0.242}, and \dg{0.457} for $j=2,3,4$. For tones 3--5 the mean was $-0.347^\circ$, whose square accounts for 58\% of that triplet's mean square error. Pooling all three differences over 36 records gave \dg{0.342} rms and a maximum absolute error of \dg{1.101}.

\section{Timing and phase errors over a long pulse sequence}
\label{sec:long}
Each Carr--Purcell--Meiboom--Gill (CPMG) train had two blocks, each with 1024 refocusing pulses between preparation and analysis pulses. Table~\ref{tab:long} uses one train per configuration at each half-gap $\tau$ (50 and 100~ns). After time-base correction we measured starts and widths at half height, retaining common skew. We removed a linear fit of unwrapped phase error versus programmed time and wrapped the residuals.

\begin{table}[!ht]
\centering
\caption{Maximum absolute errors over 4104 pulses in two CPMG records per configuration. Phase errors are residuals after linear detrending.}
\label{tab:long}
\small\renewcommand{\arraystretch}{1.12}
\begin{tabular*}{.83\linewidth}{@{\extracolsep{\fill}}lrrr@{}}
\toprule
Configuration & Start error (ns) & Width error (ns) & Phase residual ($^\circ$)\\
\midrule
ZCU216, phase cluster selected in software & 1.924 & 0.296 & 1.146\\
ZCU216, aligned reset & 1.956 & 0.286 & 0.963\\
\four{}, common clock & 1.732 & 0.258 & 2.391\\
\bottomrule
\end{tabular*}
\end{table}

In Table~\ref{tab:long}, the aligned ZCU216 and the \four{} builds carried negative setup slack ($-16$ and $-5$~ps), so those extremes apply specifically to those measured builds. Figures~4--6 and Fig.~\ref{fig:longtrain} use the ZCU216 design in Table~\ref{tab:hardware}, which met timing constraints. Unlike the detrended maxima in Table~\ref{tab:long}, the rms errors in Fig.~6 and Sec.~\ref{sec:longdetail} retain the phase trend relative to each preparation pulse.\looseness=-1\par

\clearpage
\section{Reset timing across clock domains on the ZCU216}
\begingroup\setlength{\intextsep}{5pt}\titlespacing*{\paragraph}{0pt}{4pt}{.65em}
\setlength{\abovedisplayskip}{4pt}\setlength{\belowdisplayskip}{5pt}
\label{sec:reset}
The sequencer, generator, and readout clocks realign after 28, 39, and 20 cycles, respectively. Adding a delay of $k$ sequencer cycles to a fixed schedule gives the following generator and readout clock phase indices
\begin{equation}
 g_k=11k\bmod 28,\qquad r_k=5k\bmod 7.
 \label{eq:indices}
\end{equation}
We scanned all 28 delays on an earlier ZCU216 implementation. We required an rms spread of at most \dg{1} in the 100-MHz radio-frequency (RF) phase at the direct-current (DC) gate edge over eight program reloads and at least 38 of 40 starts in one 2.87-GHz loopback phase cluster. Gaps above \dg{2} separated clusters. Eighteen delays passed both tests (Fig.~\ref{fig:cal}).

\begin{figure}[!ht]
\centering
\includegraphics[width=.90\textwidth]{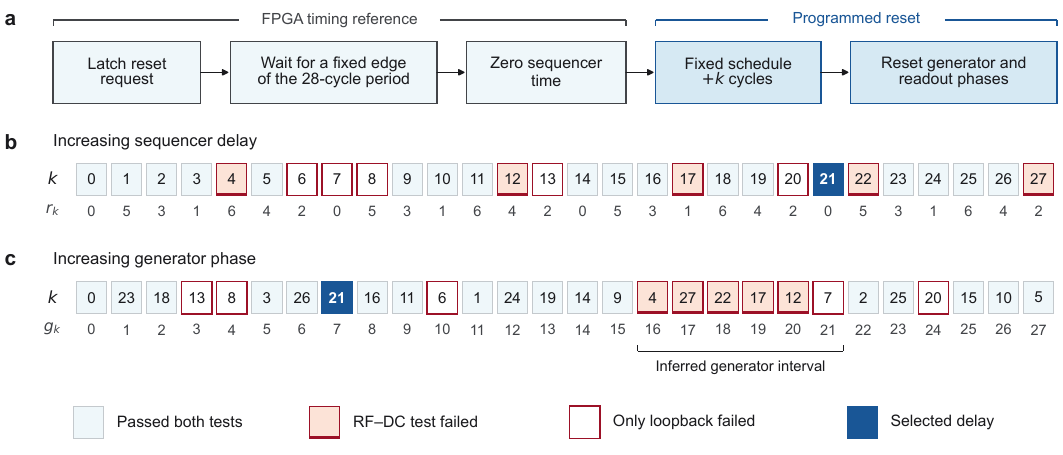}
\caption{Eighteen of 28 offsets passed both phase tests. (a) Offset $k$ added to the fixed schedule. (b),(c) Results in order of $k$ and generator phase index $g_k$, respectively. Dark blue marks $k=21$.}

\label{fig:cal}
\end{figure}

The gate test failed at $k=4,12,17,22,27$ (generator bins 16--20). We assigned the loopback-only failure within two bins of this group ($k=7$) to the generator and the other four to readout, giving $G=\{16,\ldots,21\}$ and $R=\{2,5\}$.

Let $d_n(a,B)=\min_{b\in B}\min(|a-b|,n-|a-b|)$ be the circular distance to a set of indices. For each passing delay we evaluate its smaller separation from either set in time units,
\begin{equation}
 D(k)=\min\!\left\{\frac{d_{28}(g_k,G)}{28f_{\mathrm{gen}}},
                   \frac{d_7(r_k,R)}{7f_{\mathrm{ro}}}\right\}.
 \label{eq:margin}
\end{equation}
Maximizing $D(k)$ with smaller-$k$ tie-breaking selected $k=21$, giving separations of 537 and 930~ps from $G$ and $R$. Because these distances rank candidate offsets without measuring physical timing margins, assigning the $k=7$ failure to readout would select $k=3$ instead. Adding $k=21$ to both start paths in the later design (Table~\ref{tab:hardware}, Figs.~4 and~5) preserves their relative parity, leaving whether the clock indices take equal or opposite parity to be inferred separately.

\section{First-pulse phase after a program reload}
\label{sec:starts}
Each reload replaced the instructions while the FPGA remained configured. An oscilloscope recorded both RF signals (RF1 and RF2) and the DC gate simultaneously at 25~GS/s. The gate served as trigger and time reference. A separate RF output fed the loopback receiver through a 30-dB attenuator. We fitted the carrier phases 0.8--4.4~$\mu$s after nominal RF onset and extrapolated to the linearly interpolated rising half-height crossing of the gate. Gate levels came from the intervals $-230$ to $-30$~ns and 160 to 360~ns relative to the nominal edge.

\begin{table}[!ht]
\centering
\caption{ZCU216 rms phase spreads at 2.87~GHz (degrees). Rows 1--3 share interleaved reloads. The resident program used a different design.}
\label{tab:phases}
\small\renewcommand{\arraystretch}{1.15}
\begin{tabular*}{.98\linewidth}{@{\extracolsep{\fill}}llrr@{}}
\toprule
Observation & Trials per setting & Unaligned & Aligned\\
\midrule
RF1 phase at the gate edge & 100 reloads & 101.13 & 4.21\\
First-burst difference between RF outputs & 100 reloads & 0.0563 & 0.0497\\
First-burst loopback & 100 reloads & 98.75 & 0.593\\
Loopback with a resident program & 500 starts & 99.27 & 0.213\\
\bottomrule
\end{tabular*}
\end{table}

Block bootstrap intervals (95\% percentile method, 5000 resamples of 50 blocks, two reloads per setting per block) were \dg{3.61}--\dg{4.74} for the aligned RF1 spread and $-0.00025^\circ$ to $0.01317^\circ$ for the reduction in differential spread. The RF2--RF1 phase difference varied slowly across blocks.
Averaging 63 loopback bursts per reload gave rms phase spreads of \dg{0.0459} and \dg{0.0529} at $k=21$ and 26 (100 reloads each).
\par\endgroup
\clearpage
\paragraph{Selected carrier frequencies and the 2.87-GHz control.}
For Fig.~4(a), circular means in successive \dg{120} sectors starting at \dg{0} placed the unaligned cluster centers at \dg{62.62}, \dg{184.70}, and \dg{302.95}. The sector boundaries fell in the gaps between clusters. For Fig.~4(d), we estimated a common path offset of \dg{177.447} retrospectively from the first sweep of eight phase commands and evaluated the errors on nine subsequent reloads per command.

\begin{figure}[!ht]
\centering
\includegraphics[width=.985\linewidth]{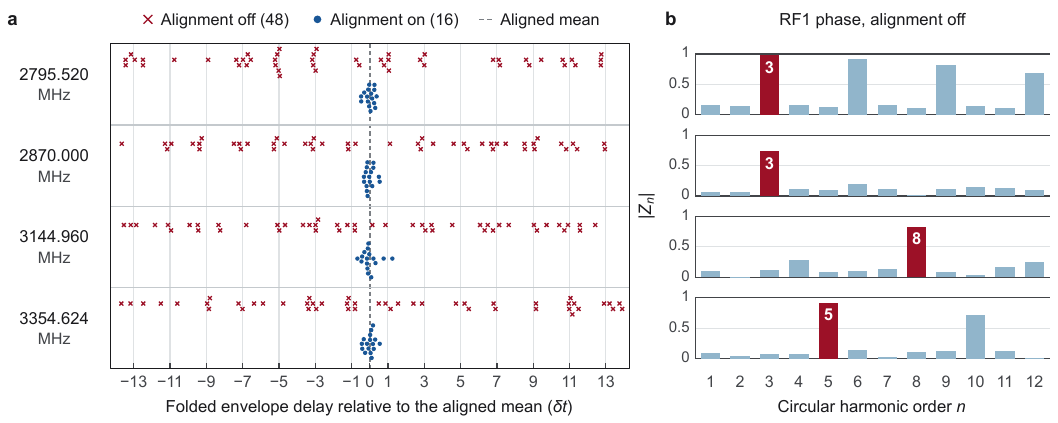}
\caption{Envelope delays and phase periodicity in Fig.~4(e). (a) Mean of the two RF envelope half-height delays from the gate, relative to the aligned mean at each carrier and folded into one generator period. Gray lines mark odd multiples of $\delta t$. Vertical offsets separate points. (b) The peak magnitudes of the unaligned RF1 phase moments (red) occur at orders 3, 3, 8, and 5.}
\label{fig:mfchecks}
\end{figure}

In (5) of the main text, $\Delta t_R=m\delta t$ with $m=28j-39s$ and $\delta t=59.62$~ps. Advancing $s$ by two changes $m$ modulo 28 by $-78\equiv6\pmod{28}$. This gives $28/\gcd(6,28)=14$ possible residues spaced by $h=2\delta t$ in delay order, irrespective of reload order. Folding the envelope delays into one generator period [Fig.~\ref{fig:mfchecks}(a)] loses the cycle count needed for phase. If envelope and reset shift by $j_E$ and $j_R$ generator cycles relative to an aligned start, their delay changes from the same gate obey $\Delta t_R=\Delta t_E+(j_R-j_E)/f_{\mathrm{gen}}$. At $fh=1/3$, $f/f_{\mathrm{gen}}=14/3$, so one extra cycle shifts phase by $-240^\circ\equiv120^\circ$ modulo a turn. Two measured envelope shifts near $15\delta t$ (885 and 898~ps) accompanied RF1 phases \dg{123.37} apart.
\paragraph{Cluster counts and phase grid offsets.}
For Fig.~4(e), each of 16 blocks sampled all four carriers in random order. At each carrier we randomly interleaved three unaligned reloads and one aligned reload with identical reset commands, programmed delay ($k=21$), gain, and attenuation. Let $\theta_\ell$ denote the unaligned phase on reload $\ell$ relative to the aligned circular mean at that carrier. Gaps above \dg{22.5} separated the phases into 3, 3, 8, and 5 clusters in order of increasing frequency. These counts held for both outputs at thresholds from \dg{15} to \dg{25} and agreed with the peak orders of $|Z_n|$ in Fig.~\ref{fig:mfchecks}(b), where
\begin{equation}
Z_n=\frac{1}{48}\sum_{\ell=1}^{48}\exp(\mathrm{i}n\theta_\ell),\qquad n=1,\ldots,12.
\label{eq:mfstats}
\end{equation}
Multiplying phases by $q$ maps the $q$ equally spaced directions onto one angle, so $|\arg Z_q|/q$ estimates the magnitude of the grid offset. Taking the aligned mean as zero and assuming no additional phase shift between start paths, we evaluated $r_{\eta,\ell}=\wrap(q\theta_\ell+\pi p\eta)/q$, wrapping to $[-\pi,\pi)$ before division. Opposite parities ($\eta=1$) yield the smaller rms residual at $fh=1/3$ and $3/8$, whereas both predictions coincide at $2/5$ (Table~\ref{tab:mfstats}).

For $fh=p/q+\epsilon$, every $q$ steps leave an extra phase of $-2\pi q\epsilon$ modulo $2\pi$. At 2.87~GHz, $fh\simeq0.3422$ gives a phase step of $-123.20^\circ$ and a residual of $-9.59^\circ$ over three steps. The aligned RF1 spreads in Fig.~4(e) range from \dg{3.86} to \dg{5.28}.
\par
\begin{table}[!ht]
\centering
\caption{RF1 phase grid offsets at nominal $fh=p/q$, predicted for $\eta=1$ and estimated from $Z_q$. The last two columns give rms deviations from the predicted directions for opposite ($\eta=1$) and equal ($\eta=0$) parities. Figure~4(e) reports spreads about group means.}
\label{tab:mfstats}
\small\renewcommand{\arraystretch}{1.12}
\begin{tabular*}{.975\linewidth}{@{\extracolsep{\fill}}rcrrrrrr@{}}
\toprule
Carrier (MHz) & $p/q$ & Clusters & $\mathrm{Re}\,Z_q$ & Predicted offset & Estimated offset & Rms ($\eta=1$) & Rms ($\eta=0$)\\
\midrule
2795.520 & $1/3$ & 3 & $-0.976$ & \dg{60} & \dg{59.04} & \dg{4.21} & \dg{56.74}\\
3144.960 & $3/8$ & 8 & $-0.827$ & \dg{22.5} & \dg{22.26} & \dg{4.39} & \dg{19.27}\\
3354.624 & $2/5$ & 5 & $+0.920$ & \dg{0} & \dg{0.18} & \dg{4.68} & \dg{4.68}\\
\bottomrule
\end{tabular*}
\end{table}
\par
At 3354.624~MHz, $\arg(Z_5)/5=-0.18^\circ$. Resampling 16 complete blocks 10\,000 times, with the aligned mean recomputed each time, produced a 95\% percentile interval of $-2.90^\circ$ to \dg{2.72}. This includes zero and leaves subdegree offsets unresolved. Agreement across RF outputs checks channel consistency because the outputs share a clock and reset path.
\clearpage
\paragraph{Start alignment at 21 equally spaced frequencies.}
The sweep in Fig.~5 covered 2.50--3.50~GHz in 50-MHz steps, one carrier at a time. We used the same randomized block design as in Fig.~4(e), here with 21 carriers per block. For both experiments, the fits used the programmed frequencies, which differed from nominal by at most 11.1~Hz.
\begin{figure}[!ht]
\centering
\includegraphics[width=\linewidth]{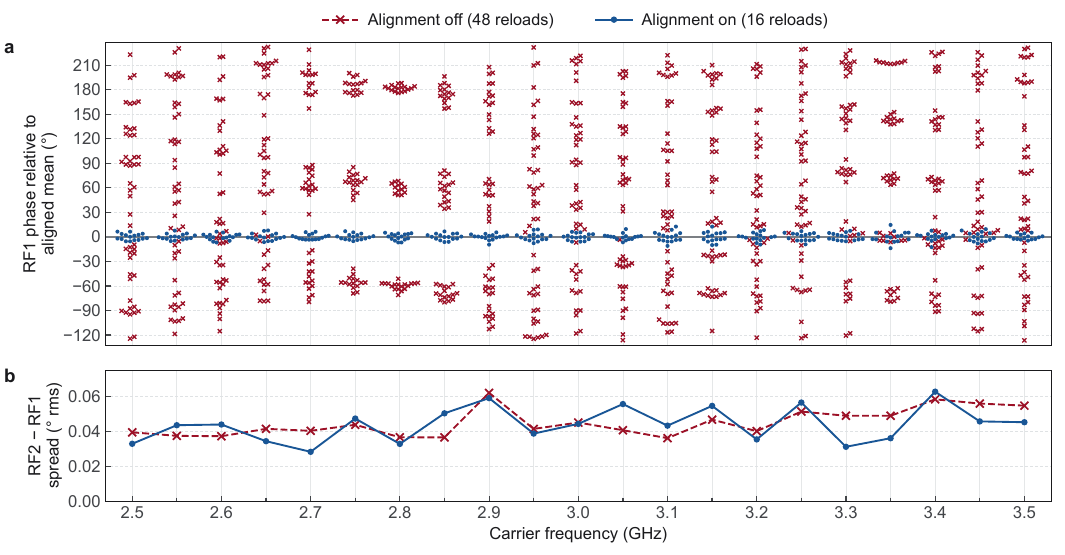}
\caption{Start alignment narrowed the gate-referenced phase distribution at every frequency. The differential spread remained small in both settings. (a) RF1 phase extrapolated to the 50\% crossing of the rising gate edge for 48 unaligned and 16 aligned reloads per carrier. Zero denotes the aligned circular mean at each frequency. The plotting interval is $[-127.5^\circ,232.5^\circ)$. Horizontal offsets separate overlapping points. (b) Wrapped rms spread of the phase difference RF2 minus RF1 from the same reloads, about the circular mean for each frequency and setting.}
\label{fig:sweep}
\end{figure}
\paragraph{Phase spread across reloads.}
With a separate phase origin at each carrier [Fig.~\ref{fig:sweep}(a)], the RF1 spreads ranged from \dg{91.00} to \dg{109.19} before alignment and from \dg{3.03} to \dg{6.42} after alignment. We pooled the 21 spreads by taking their root mean square for each setting. The RF1 spread fell from \dg{98.99} to \dg{4.29}, while the differential spread changed from \dg{0.0456} to \dg{0.0450} [Fig.~\ref{fig:sweep}(b)]. We resampled the 16 complete blocks 10\,000 times, retaining all frequencies and both settings together and recomputing the circular means. The 95\% percentile intervals were \dg{3.86}--\dg{4.40} for aligned RF1 and $[-0.00085^\circ,0.00331^\circ]$ for the reduction in differential spread (estimate \dg{0.00060}). The latter includes zero.

To match sample sizes, we grouped unaligned reloads by their order within each block at each carrier. The pooled spreads of the resulting subsets ranged from \dg{85.99} to \dg{92.76}. Relative to the same aligned sample, every subset showed a reduction at every frequency. The mean resultant length $|\langle\exp(\mathrm{i}\phi)\rangle|$, independent of phase origin, rose from below 0.21 to above 0.99 at each carrier using all reloads.
\paragraph{Periodicity and resolved clusters.}
A peak in $|Z_n|$ indicates angular periodicity. Resolving $n$ clusters also requires gaps between the sampled groups. At 2.80, 3.15, and 3.35~GHz, the unaligned phases formed three, eight, and five clusters, respectively, for gap thresholds from \dg{15} to \dg{25}. At 3.00~GHz, extending (\ref{eq:mfstats}) to order 14 gave a maximum at $|Z_{14}|=0.556$, but thresholds of \dg{15}, \dg{22.5}, and \dg{25} gave 11, 3, and 2 groups. These data do not resolve 14 clusters.
\paragraph{Sensitivity to gate timing.}
Let $\Delta t_R$ denote the change in reset delay relative to the true gate edge and $e_g$ the estimated edge time minus its true time. With $\phi_{i0}$ the fixed path phase and $\epsilon_i$ the residual from the channel and fit, the phase at the measured edge is
\begin{equation}
\widehat{\phi}_i=\wrap\!\left[\phi_{i0}-2\pi f_i\Delta t_R+2\pi f_i e_g+\epsilon_i\right].
\label{eq:phimeas}
\end{equation}
At equal frequencies, subtraction cancels both common timing terms. At 2.87~GHz the aligned RF1 spread of \dg{4.21} (Table~\ref{tab:phases}) corresponds to 4.07~ps including gate uncertainty. The 26~ps in Fig.~4(b) is the rms spread of the delay between the gate and RF1 envelope half-height crossings.

At 3.35~GHz, the aligned RF1 and RF2 phases referenced to the interpolated 50\% crossing of the gate had rms spreads of \dg{6.42} and \dg{6.41}. The rms spread of the RF2 minus RF1 phase difference was \dg{0.036}. With the same carrier fits, locating the midpoint by a line fit to the 25\%--75\% rise or averaging the 40\% and 60\% crossing times gave RF1 spreads of \dg{4.10} and \dg{3.30}, respectively. Across 21 carriers the corresponding pooled spreads were \dg{3.23} and \dg{3.88}.
\clearpage
\section{Phase references and independent controls}
\label{sec:phases}
A common delay shifts both equal-frequency carriers relative to the gate edge but cancels from their phase difference.

\begin{figure}[!ht]
\centering
\includegraphics[width=.855\textwidth]{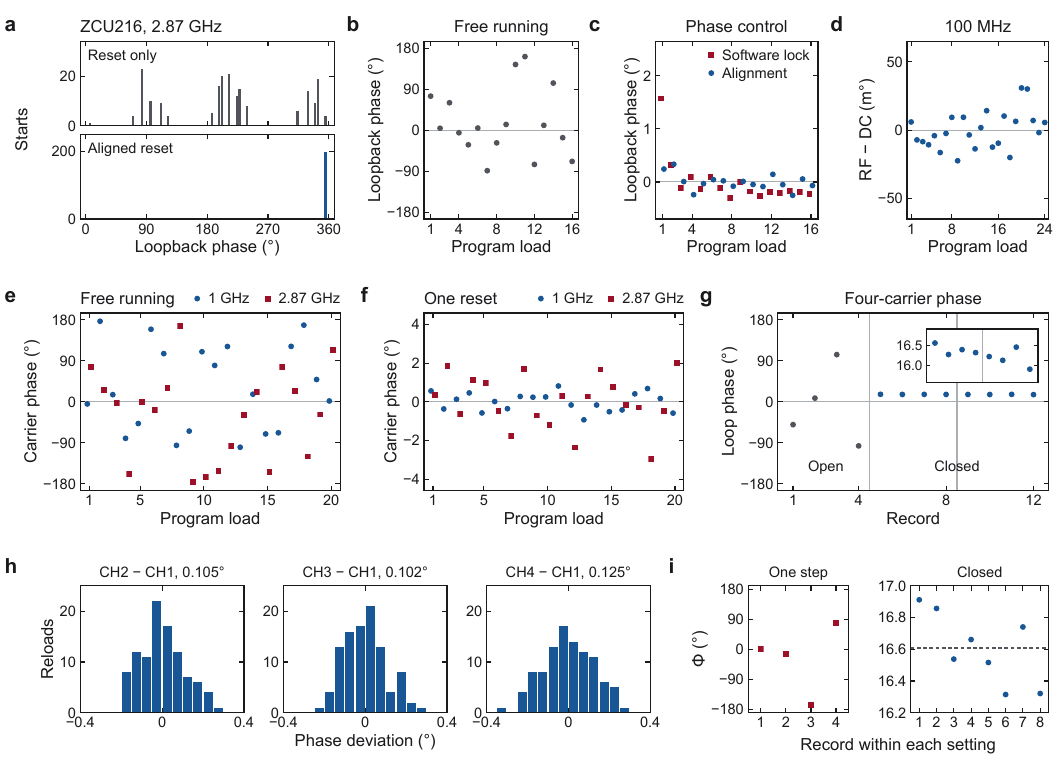}
\caption{Phase spread for different references. (a)--(c) ZCU216 loopback phase. Software lock selects one phase cluster. (d) RF phase at the DC gate edge. (e),(f) Carrier phase relative to the envelope on the \four{} with free-running and reset oscillators. (g),(i) Four-carrier loop phase on the same board. Open and closed denote unequal and equal frequency differences. One step denotes a mismatch of one digital frequency increment. (h) Phase differences of ZCU208 channels CH2--CH4 relative to CH1, with means removed.}
\label{fig:phase}
\end{figure}

\paragraph{Software selection and hardware alignment.}
In a separate ZCU216 loopback test, resetting the oscillators alone yielded 18 phase clusters across 200 starts [Fig.~\ref{fig:phase}(a)]. Software selection of one cluster required 11.8 attempts per reload on average. Over 16 reloads per setting, the rms spread was \dg{73.91} with free-running oscillators, \dg{0.43} with software selection, and \dg{0.15} with hardware alignment (Sec.~\ref{sec:reset}) [Fig.~\ref{fig:phase}(b),(c)]. At 100~MHz the RF phase at the DC gate edge had an rms spread of \dg{0.0135} over 24 reloads [Fig.~\ref{fig:phase}(d)].

\paragraph{Changing the reference on the \four{}.}
The sequencer and generators on the \four{} share a clock. In 20 reloads at 2.87~GHz, one reset per program reduced the phase spread relative to the microwave envelope from \dg{102.42} to \dg{1.35} [Fig.~\ref{fig:phase}(e),(f)]. Referencing the same reset records to the DC gate yielded \dg{10.51}. Both estimates used three pulses per reload and several edges to define the time origin.

\paragraph{Four-carrier closure.}
On the \four{}, the loop phase $\Phi=(\phi_{e2}-\phi_{e1})-(\phi_{n0}-\phi_{n1})$ compares the phase difference of the microwave pair ($e1,e2$) with that of the RF pair ($n0,n1$) after removal of the programmed offsets. In Fig.~\ref{fig:phase}(g), four records had a 40-kHz mismatch between the frequency differences. Eight records with matched differences had a sample standard deviation of \dg{0.2}, and exact matching on the 32-bit digital frequency grid ($f_s/2^{32}=1.8311$~Hz at $f_s=7864.32$~MHz) yielded an rms spread of \dg{0.211} over eight records in a separate test [Fig.~\ref{fig:phase}(i)]. Fixed path differences can shift the mean phase.

\paragraph{Four converter tiles.}
Advancing the waveform by $\tau$ advances its phase by $2\pi f\tau$ modulo $2\pi$. Advancing only the envelope preserves the carrier phase. Unlike the configuration in Table~\ref{tab:hardware}, the four ZCU208 channels bypassed the adder. We sampled one 1-GHz output per tile at 25~GS/s through baluns and cables. We advanced only the fourth envelope by 4.883~ns (three generator cycles at 614.4~MHz) while keeping the carrier phase continuous. Advancing the entire waveform instead would have shifted the phase by $-42.2^\circ$ modulo $360^\circ$. We fitted phases 0.5--3.5~$\mu$s after the trigger. With timing correction, the three phase differences relative to the first signal had rms spreads of \dg{0.105}, \dg{0.102}, and \dg{0.125} over 100 reloads [Fig.~\ref{fig:phase}(h)]. After coherent demodulation and Gaussian smoothing ($\sigma=1$~ns), the mean arrival-time spans at 40\%, 50\%, and 60\% of the plateau were 0.434, 0.439, and 0.460~ns.

\clearpage
\section{Multitone measurements and electrical readout}
\begingroup
\fontsize{9.5}{10.6}\selectfont
\titlespacing*{\paragraph}{0pt}{4pt}{.65em}
\setlength{\abovedisplayskip}{4pt}\setlength{\belowdisplayskip}{5pt}
\setlength{\abovedisplayshortskip}{2pt}\setlength{\belowdisplayshortskip}{4pt}
\label{sec:extra}
\paragraph{Envelope error on the ZCU216 and ZCU208.}
For tone $j$ in record $r$, the predicted complex envelope before filtering is $A_j c_{rj}a_j(t-\tau_j)$. The programmed envelope $a_j$ has unit peak, $A_j$ and $\tau_j$ are the calibrated baseline complex peak and delay, and $c_{rj}$ is the quantized complex command relative to baseline. We demodulated both the measured RF waveform and the predicted sum with a 250-ns Blackman window to obtain $z_{rj}$ and $\hat z_{rj}$. For a set $\mathcal I$ of record--tone pairs,
\begin{equation}
W_j=\{t:|a_j(t-\tau_j)|>1/2\},\qquad e_{rj}=\frac{\sqrt{\langle |z_{rj}-\hat z_{rj}|^2\rangle_{W_j}}}{|A_j c_{rj}|},\quad
E(\mathcal I)=\sqrt{\frac{1}{|\mathcal I|}\sum_{(r,j)\in\mathcal I} e_{rj}^2}.
\end{equation}
The pooled error combines the rms errors of the filtered complex envelopes, each evaluated over its own half-height window.

\paragraph{Individual tone control on the ZCU216.}
In increasing frequency order the five envelopes were rectangular, Gaussian, flat with cosine edges, Hann, and Blackman. Figure~1(c) uses the programmed shapes, relative gains, initial phases, and start times of the first baseline with illustrative carriers at 4--8~MHz. Each oscillator reset at its own pulse start. For Fig.~2 a 25-GS/s oscilloscope recorded the RF sum, gate and a separate 3.09816-GHz pilot. The gate resolved the integer pilot cycle. The intercept and slope of the unwrapped pilot phase corrected the origin and time base. We averaged baseline power at the 50-$\Omega$ input from 0.744 to \us{4.744}.

We fitted both quadratures of each isolated pulse by least squares at the delay minimizing the RF residual. Mean delays and complex gains from three pulses per tone fixed all 36 predictions. At 250~ns, $E$ was 0.680\% for six baselines and 0.682\% for 30 steps. All 11 of 180 errors $e_{rj}$ above 1\% occurred on the two outer tones (maximum 1.184\%). With $W_j$ fixed, Blackman windows of 125, 250, and 500~ns yielded $E$ of 0.858\%, 0.682\%, and 0.570\% over all records. The pooled rms of $D_j$ varied less (\dg{0.344}, \dg{0.342}, \dg{0.336}).

Each block contained ten steps in random order between two baselines. For each tone, we projected the measured envelope onto its filtered template over $W_j$. Let $Z$ denote the complex projection at acquisition time $T_r$ and $B_0,B_1$ the baseline projections at $T_0,T_1$. The response relative to the interpolated baseline and the ratio of the two endpoints are
\begin{equation}
R=\frac{Z}{(1-w)B_0+wB_1},\qquad R_{\rm base}=\frac{B_1}{B_0},\qquad
w=\frac{T_r-T_0}{T_1-T_0}.
\end{equation}
Figure~2(b),(c) uses $R/c_{rj}$, with $c_{rj}=1$ for each unaddressed tone. We averaged magnitudes before conversion to dB and phases circularly over three blocks. For steps on $j$ observed on $k$ ($j\to k$), the table gives the largest absolute off-diagonal responses as signed means $\pm$ sample standard deviations.

\begin{center}
\begingroup
\begin{tabular}{@{}lcccc@{}}
\toprule
Step & Tones & Gain change (dB) & Tones & Phase change ($^\circ$)\\
\midrule
$-6$~dB & $3\to2$ & $+0.0289\pm0.0139$ & $2\to4$ & $+0.195\pm0.057$\\
$+90^\circ$ & $1\to2$ & $+0.0234\pm0.0045$ & $1\to4$ & $-0.230\pm0.210$\\
\bottomrule
\end{tabular}
\endgroup
\end{center}

For a \dg{90} step on tone~1, the finite-window projection gave a gain change on tone~2 of 0.02339~dB for the linear sum and 0.02344~dB measured. The corresponding phase changes were $-0.251^\circ$ and $-0.175^\circ$. For a $-6$-dB step on tone~3, the predicted and measured gain changes on tone~2 were 0.00004 and 0.02886~dB. The rms baseline differences across 15 tone--block pairs were 0.018~dB and \dg{0.303}. These differences quantify baseline repeatability and do not bound coupling between tones.

\paragraph{ZCU216 power sweep.}
At each power in Fig.~3(c), three isolated pulses per tone provided one calibration shared by all three blocks. We averaged the three values of $E$ for two baselines and five tones per block. Here the sample standard deviation excludes recalibration uncertainty, while the undriven background measures the rms across five tones. The same baseline statistic gave $(0.680\pm0.032)\%$ at $-25.09$~dBm in Fig.~2 and $(0.601\pm0.028)\%$ at $-25.08$~dBm in the independent power sweep.

For each step on tone~3 in Fig.~3(d), we computed the rms of $100|R-1|$ over the four other tones and then averaged across three blocks. The same calculation with $R_{\rm base}$ measures repeatability. Interpolation in $R$ and direct comparison of the two baselines in $R_{\rm base}$ weight baseline noise differently.

\paragraph{ZCU216 two-tone detection criterion.}
For Fig.~3(a),(b), we varied the power per tone in 3-dB steps over seven levels. A four-term Blackman--Harris window of \us{16} provided a 125-kHz equivalent noise bandwidth. Each level had five two-tone records and two single-tone controls. All levels shared three undriven and three reference-only controls. For each record we took the 95th percentile of the power in 62.5-kHz bins 0.5--5~MHz to either side of the product. The detection threshold was 6.02~dB above the larger of the highest such percentile and the highest control power at the product frequency. Detection required the linear mean and at least four of five product powers to exceed threshold. At $-13.31$~dBm per tone, both products exceeded threshold in all five records. Figure~3(b) normalizes the mean, or the larger of the threshold and the strongest unresolved observation, to the mean power of the adjacent carrier.

\paragraph{ZCU208 fixed calibration.}
For Fig.~\ref{fig:other-tones}(h)--(j), one isolated pulse per tone through the same balun and acquisition path fixed the calibration for all records. The slope and intercept of the unwrapped phase of a 2.4-GHz pilot corrected the time base and origin. The six baselines and 30 step records gave pooled errors of 0.589\% and 0.597\%, respectively. The pooled error over all 36 records was 0.596\%.

\paragraph{ZCU208 response of unaddressed tones.}
Table~\ref{tab:response} uses the same baseline interpolation, three-block averaging, and $j\to k$ notation as the ZCU216 test.
\par\smallskip\noindent
\begin{minipage}{\linewidth}
\captionsetup{type=table}
\centering
\caption{Largest responses of unaddressed tones on the ZCU208. Entries are signed three-block means selected by magnitude.}
\label{tab:response}
\begin{tabular*}{.87\linewidth}{@{\extracolsep{\fill}}lcc@{}}
\toprule
Command on one tone & Gain change of another tone & Phase change of another tone\\
\midrule
$-6$~dB & $+0.0283$~dB $(3\to4)$ & $+0.135^\circ$ $(3\to1)$\\
$+90^\circ$ & $+0.0416$~dB $(3\to4)$ & $-0.180^\circ$ $(5\to2)$\\
\bottomrule
\end{tabular*}
\end{minipage}\par\smallskip\noindent
With tone~2 fixed, a mixing product at $2f_3-f_2$ shifts by twice the frequency change of tone~3. Its phase also changes by twice the phase step on tone~3. We cycled that phase through four quadratures and raised $f_3$ by 16~MHz. The alternating component fell from 5.45 to 0.45~$\mu$V at $f_4$ and rose from 0.63 to 4.62~$\mu$V at $f_4+32$~MHz. At these four phases, orders $+2$ and $-2$ produce the same alternating response.

\paragraph{Oscilloscope scale on the \four{}.}
For each of the two lowest-frequency tones in Fig.~\ref{fig:other-tones}(a)--(f), the measured amplitude difference between simultaneous and isolated playback had opposite signs at the two oscilloscope scales (40 and 100~mV/div). For equally spaced carriers, the second phase difference $C_k=\phi_{k-1}-2\phi_k+\phi_{k+1}$ cancels a common phase offset and a common delay. At 40~mV/div, the differences between measured and programmed $C_k$, wrapped to $[-\pi,\pi)$, had a maximum magnitude of \dg{0.456} and a pooled standard deviation of \dg{0.190} (28 records, seven program reloads). At 100~mV/div these values were \dg{0.931} and \dg{0.307} (24 records). The three differences within each record share tones and are correlated.

\paragraph{Frequency-selective readout on the \four{}.}
We used a separate loopback measurement to assess frequency selectivity of the complete transmit and receive path. After 30~dB of attenuation, the same signal digitized on the \four{} fed a direct receiver and a 64-channel polyphase filter bank.

For five tones spaced by 50~MHz from 2.80 to 3.00~GHz, we normalized each channel to its response to the corresponding isolated tone. The maximum and median off-diagonal responses were $-54.1$ and $-59.8$~dB. With all five tones present, amplitudes fell by 1.3\%--1.5\% in the filter bank and 0.7\%--1.6\% in the direct path.

\section{Optical contrast and spin echo on the \four{}}
\label{sec:count}
For the nitrogen-vacancy (NV) ensemble in diamond, each trace in Fig.~8(b)--(d) combines two scans with 1500-ns signal windows. Hardware and offline counting of the same detector signals yielded 17\,738 and 17\,742 events, respectively, over 48 windows. The fit in Fig.~8(b) uses all 101 unbinned points. For display, adjacent points are averaged in groups of five with inverse-variance weights, leaving the final point ungrouped.

Let $\Delta f$ be the spin transition frequency minus the microwave carrier frequency. The spin phase advances by $2\pi\Delta f\tau$ in the carrier frame during free evolution. For pulse phases $\phi_1$ and $\phi_2$, the Ramsey contrast is
\[
C_{\mathrm R}(\tau)=B+A(\tau)\cos[2\pi\Delta f\tau-(\phi_2-\phi_1)+\phi_0].
\]
Here $B$ and $\phi_0$ are constants, and the two 55-ns pulses in Fig.~8(d) share a 1609.678-MHz carrier with fixed $\phi_1$ and ramp rate $d\phi_2/d\tau=2\pi\times12~\mathrm{MHz}$. The resulting Ramsey fringe appears at frequency $|\Delta f-(d\phi_2/d\tau)/(2\pi)|$, and we fitted exponentially damped sinusoids to both the Rabi and Ramsey traces in Fig.~8(c),(d) with inverse-variance weights.

For each echo point in each run, we summed the signal and reference counts $S$ and $R$ over three blocks with 200-ns detection windows. For independent Poisson counts the contrast and its propagated standard error are
\[C=\frac{2(R-S)}{R+S},\qquad \sigma_C=4\sqrt{\frac{RS}{(R+S)^3}}.\]
For the reference we shifted the phase of the final $\pi/2$ pulse by $\pi$. For the two preparation phases $0$ and $\pi$, we obtained contrasts $C_0$ and $C_\pi$. The echo signal and its standard error are
\[E_{\mathrm{echo}}=\frac{C_\pi-C_0}{2},\qquad \sigma_{E_{\mathrm{echo}}}=\frac{\sqrt{\sigma_\pi^2+\sigma_0^2}}{2}.\]
Points in Fig.~8(e) are inverse-variance means across runs. At $t=\us{10}$ the echo exceeded the control without refocusing in each run. The refocusing pulse lies midway between the two $\pi/2$ pulses, whose centers are separated by $t$.

Across the six echo runs, the microwave carrier settings ranged from 1612.703 to 1615.028~MHz and the $\pi$-pulse widths from 114.305 to 129.864~ns. The joint fit to the 96 echo measurements used weights $1/\sigma_{E_{\mathrm{echo}}}^2$. We assumed a common decay time $T$ and allowed only the amplitude $A_r$ to vary between runs in the model
\[E_{\mathrm{echo},r}(t)=A_r\exp[-(t/T)^p]+b.\]
Figure~8(e) of the main text plots the mean fitted amplitude for exponential decay ($p=1$) without a baseline ($b=0$), giving $T=199~\mu$s, whereas freeing a common baseline shifts the estimate to $134~\mu$s. Corresponding Gaussian fits ($p=2$) yield $174$ and $102~\mu$s, with all four models spanning decay times of 102--199~$\mu$s at comparable goodness of fit ($\chi^2=70.4$--$73.5$ for 88--89 degrees of freedom).

\section{Pulse phases and reconstructed envelopes on the \four{}}
\label{sec:shape}
Figure~\ref{fig:other-drives} in Sec.~\ref{sec:other-drives} shows the reconstructed pulse axes (a)--(d), envelopes (e),(f) and fit residuals (g).

We acquired Fig.~\ref{fig:other-drives}(a)--(d) separately at 25~GS/s. In XY8-$N$, $N$ counts repetitions of the eight-pulse axis pattern $XYXYYXYX$. Each XY8-4 block therefore contained 32 refocusing pulses of nominal width 40~ns between two $\pi/2$ pulses at $\tau=100$~ns. The unwrapped phase slope over 34 pulses gave a $-9.52$-ppm relative clock offset. Panel (c) references phase to the first pulse shown and (d) references time to the $Y$ pulse at half height.

In Fig.~\ref{fig:other-drives}(e), we demodulated the measured and programmed signals at 1472.16 and 1470.00~MHz with a Hann window spanning two beat periods (\us{0.926}), omitting one period at each end. In (f), two outputs ran simultaneously. Shifting the upper carrier to 3000~MHz kept it in the first Nyquist zone and scope passband. We show periods 2 and 3 (250.24~ns each), removing a constant phase per carrier and scaling amplitudes to generator full scale.

We fitted complex gain, delay, and frequency offset per record and channel. Above $10^{-3}$ of the programmed peak we divided the rms error by the rms target amplitude. After these per-record fits, the mean waveform residuals were 0.952\% for the composite drive (40 records) and 0.885\% and 1.773\% at 1498 and 3000~MHz (28 records).

\par\endgroup
\clearpage
\section{Timing and phase across pulse sequences}
\label{sec:trains}
\begin{figure}[!ht]
\centering
\includegraphics[width=.97\linewidth]{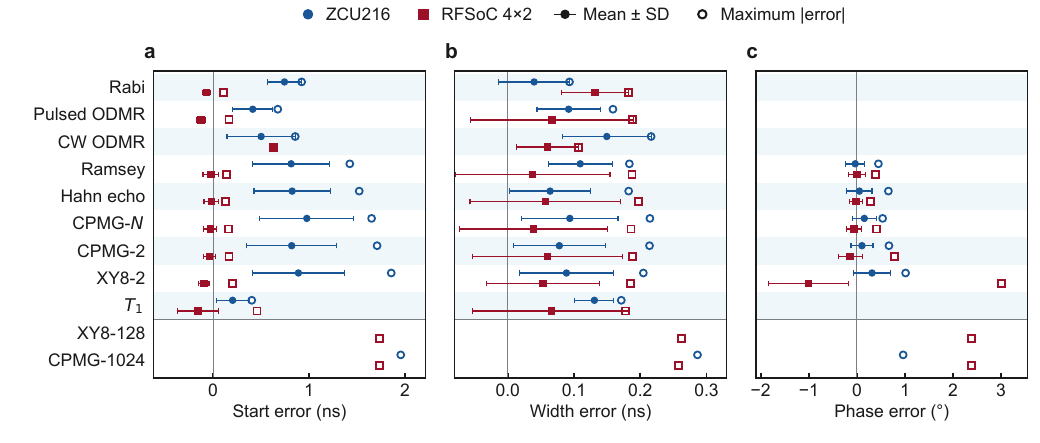}
\caption{Errors in (a) start time, (b) width, and (c) relative phase. CPMG-$N$ varies the refocusing pulse count $N$. CPMG-2 and XY8-2 vary $\tau$ with two refocusing pulses and two XY8 units per block, respectively. Filled symbols and bars give the pulse-weighted mean and one pooled standard deviation (SD). Open symbols give maximum absolute errors. Only maxima are shown for XY8-128 on the \four{} and CPMG-1024 on the aligned ZCU216 and the \four{} (Table~\ref{tab:long}).}
\label{fig:trainstats}
\end{figure}

Figure~\ref{fig:trainstats} compares electrical pulse errors on the ZCU216 and the \four{} (166 pulses per board for the nine short sequences). The sequences include pulsed and continuous-wave (CW) optically detected magnetic resonance (ODMR) and longitudinal relaxation ($T_1$). We referenced pulse starts to the laser gate and phases to the first pulse of each block. Widths were measured at half height.

On the \four{}, two XY8-128 records ($\tau=50$, 100~ns) contained 2052 pulses each. The largest absolute errors were 1.733~ns in start, 0.262~ns in width, and \dg{2.385} in phase. Across these and the two CPMG records (Sec.~\ref{sec:long}), start errors had means of $-1.493$ to $-1.459$~ns and standard deviations of 0.149--0.176~ns. The standard deviation of the detrended phase was \dg{0.997}--\dg{1.104}.

\section{Six simultaneous fields for two closed frequency loops}
\label{sec:six}
\begin{figure}[!ht]
\centering
\includegraphics[width=.94\linewidth]{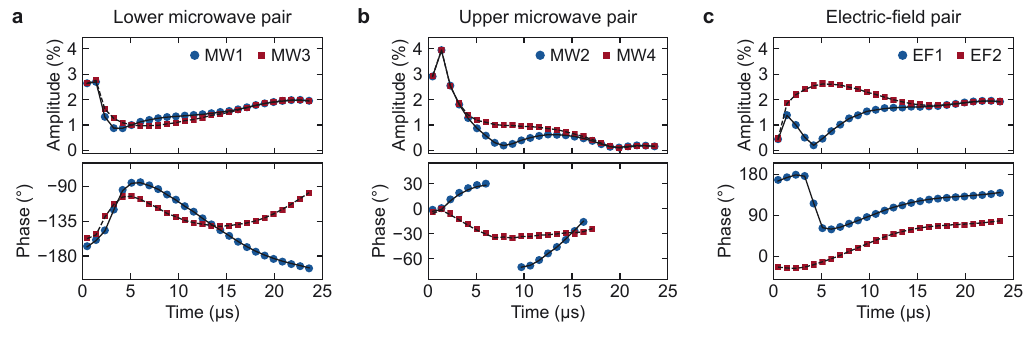}
\caption{Six generators on the \four{} delivered six simultaneous drives across two outputs. We reconstructed all six waveforms from the same segment of one oscilloscope record. Points and curves show measured and programmed waveforms for (a) the lower and (b) upper microwave pairs and (c) the electric-field pair. With fixed timing calibration we jointly fitted each pair in 26 windows of \us{0.926} (\us{24.068} of \us{24.925}). Phases at window centers use the branch nearest the target and are shown above 10\% of peak programmed amplitude.}
\label{fig:six}
\end{figure}

The four microwave (MW) and two electric-field (EF) drives in Sec.~S16 form two closed frequency loops and repeat every \us{266.7} (Fig.~\ref{fig:six}). We fixed MW1 and MW3 at 1468.11 and 1465.95~MHz and lowered MW2, MW4, EF1 and EF2 by 1271.89~MHz to 3000, 3002.16, 1531.89 and 1536.21~MHz. The signed shifts sum to zero in each loop, preserving $f_{\mathrm{MW2}}-f_{\mathrm{MW1}}=f_{\mathrm{EF1}}$ and $f_{\mathrm{MW4}}-f_{\mathrm{MW3}}=f_{\mathrm{EF2}}$.

Over 36 records, the mean shape residuals were 0.978\% and 1.774\% for the lower and upper microwave bands. The weaker EF band showed a residual of 10.282\%, comparable to its estimated noise contribution of 9.374\%.

\clearpage
\section{Timing and rotation axes over 1024 refocusing pulses}
\label{sec:longdetail}
An $X$ or $Y$ refocusing pulse reverses the sign of the longitudinal coupling in the toggling frame. The axes determine how rotation errors combine. We held pulse times and widths fixed on the ZCU216 and compared 128 repetitions of $XYXYYXYX$ with 1024 rotations about $Y$ (CPMG). Each block began with an $X$ preparation pulse and ended with a $-X$ or $+X$ analysis pulse, both of angle $\pi/2$.

\begin{figure}[!ht]
\centering
\includegraphics[width=.985\linewidth]{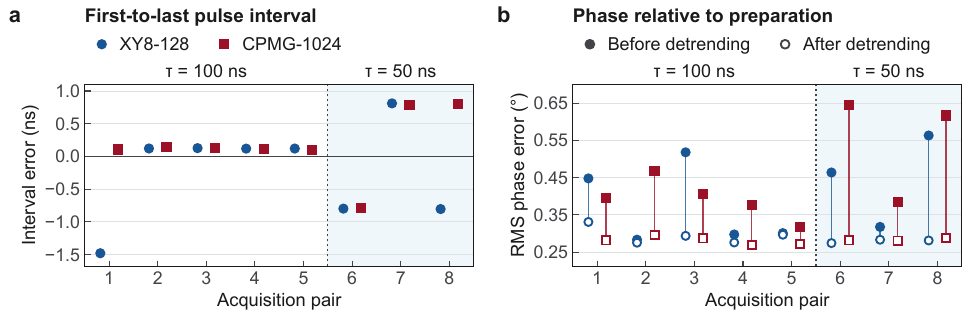}
\caption{Paired XY8-128 (circles) and CPMG-1024 (squares) sequences on the ZCU216. (a) Measured minus programmed interval from the first preparation pulse to the final analysis pulse. (b) Rms phase error per record, relative to the preparation pulse in each block. Filled and open symbols give the errors before and after subtracting a separate linear fit in each block.}
\label{fig:longtrain}
\end{figure}

\paragraph{Resolving the rotation axes.}
The ZCU216 design of Fig.~4 used an internal trigger for these trains, with start alignment disabled. We reset the phase once before the first gate and let the carrier run through both blocks. We sampled the RF output and gate together at 25~GS/s over \us{540}. Excluding 4~ns at each edge, we fitted both quadratures at 2.87~GHz to obtain each phase $\phi_i$. For programmed axis $\alpha_i$, the error $\delta\phi_i=\wrap(\phi_i-\phi_0-\alpha_i)$ is relative to the preparation phase $\phi_0$ of that block and cancels any common rotation [Fig.~6(c) of the main text].

\paragraph{Rounding on the sequencer clock.}
A 40-ns pulse and $2\tau=200$~ns give a 240-ns start spacing. Repeating the nearest whole number of clock cycles on the \four{} would accumulate 73.26~ns of error over 1023 intervals. Rounding each absolute start limits the scheduling error to half a sequencer cycle, or 1.163~ns on the ZCU216 and 1.018~ns on the \four{}. Section~\ref{sec:trains} reports the electrical measurements on the \four{}.

With a fixed spacing of 96 sequencer clock cycles, the eight-pulse pattern repeats. In an offline compilation for the \four{}, encoding this pattern as a loop reduced the two-block XY8-128 program from 2074 to 70 words without changing the timing or phase of any of the 2052 pulses.

\paragraph{Timing and phase across repeated acquisitions.}
For both start spacings (240 and 140~ns), the detected pulses matched the programmed sequence one for one [Fig.~\ref{fig:longtrain}]. The ZCU216 data in Table~\ref{tab:long} were acquired separately.
\clearpage
\begin{table}[!ht]
\centering
\caption{Long trains on the ZCU216. We computed each statistic over 2052 pulses per record and averaged with equal weight across records. The last column gives the rms phase error after fitting a separate line in each block.}
\label{tab:train216}
\small\renewcommand{\arraystretch}{1.14}
\begin{tabular*}{.92\linewidth}{@{\extracolsep{\fill}}lrrrrr@{}}
\toprule
Sequence & $\tau$ (ns) & Records & Start error SD (ps) & Phase error rms ($^\circ$) & Residual rms ($^\circ$)\\
\midrule
XY8-128   & 100 & 5 & 506 & 0.370 & 0.295\\
CPMG-1024 & 100 & 5 & 505 & 0.393 & 0.281\\
XY8-128   &  50 & 3 & 506 & 0.448 & 0.280\\
CPMG-1024 &  50 & 3 & 506 & 0.548 & 0.283\\
\bottomrule
\end{tabular*}
\end{table}

We measured each RF half-height crossing relative to the preceding gate and corrected a fixed path offset of $-6.330$~ns obtained from two independent calibration records. For each pulse, the start error is the corrected arrival time minus the scheduled start time. Table~\ref{tab:train216} reports the mean of the within-record population standard deviations. This spread includes timing quantization and uncertainty in locating the pulse edges. Computing rms errors relative to the nominal times before sequencer rounding gives group means in the range 0.848--0.852~ns.

In the first XY8 record [Fig.~\ref{fig:longtrain}(a)], the interval from the first preparation pulse to the final analysis pulse was 1.480~ns shorter than programmed. In the remaining records at $\tau=100$~ns, this interval was longer by 0.099--0.140~ns. We retained the first record in all statistics. At $\tau=50$~ns, the deviations ranged from $-0.804$ to $+0.811$~ns.

\section{Timing reference for microwave phase reversals}
\label{sec:eye}
\begin{figure}[!ht]
\centering
\includegraphics[width=.98\linewidth]{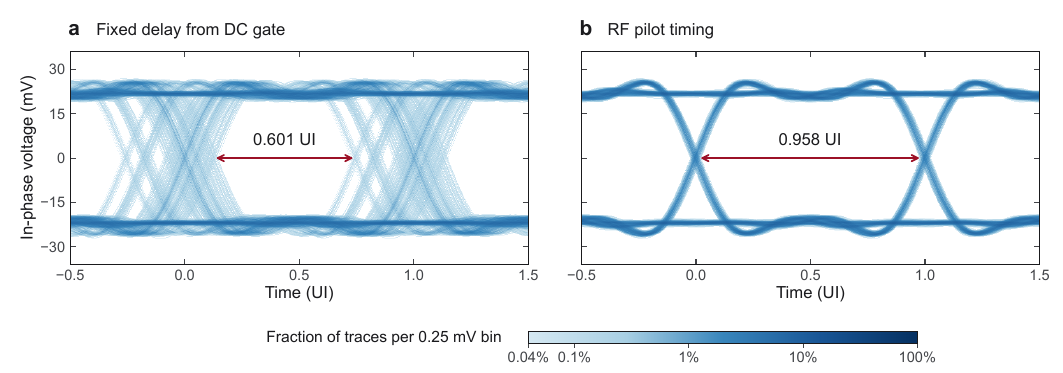}
\caption{Binary phase-shift keying at 215.04~Mb/s. Both eyes show the same 20 bursts, one per program reload. (a) Symbol times follow a fixed delay from the DC gate. (b) Each burst is shifted offline by the measured displacement of the RF reference onset. Color gives the fraction of traces in each voltage bin at a given time. Arrows mark the eye width in unit intervals (UI), each equal to one 4.650-ns symbol period.}
\label{fig:eye}
\end{figure}

To separate timing shifts common to both RF signals from fluctuations in individual phase reversals, we compared two time references for the same ZCU216 records (Fig.~\ref{fig:eye}). A seventh-order pseudorandom binary sequence with a period of 127 symbols controlled phase reversals of a 2.87-GHz carrier. A second signal on the same converter tile provided a coherent reference. Reset alignment (Sec.~\ref{sec:reset}) was disabled.

We sampled both RF signals and the gate at 25~GS/s. Both analyses used the same phase reference and a 500-MHz low-pass filter after demodulation. For symbol duration $T$ and crossing errors $\epsilon$ (64 transitions per burst), the eye width was $T-[P_{99}(\epsilon)-P_{1}(\epsilon)]$, where $P_q$ is the $q$th percentile.

Offline alignment to the RF reference onset widened the eye from 0.601 to 0.958~UI. Across bursts, the standard deviation of the median crossing errors dropped from 459 to 14~ps, showing that most horizontal spread arises from a timing shift shared by both RF signals relative to the gate. Figure~4 of the main text tests hardware alignment separately.

\clearpage
\section{Pulse shaping and spectral selectivity}
\label{sec:selectivity}
For a resonant pulse of fixed phase, the integrated Rabi frequency sets the rotation angle. For a weakly driven neighboring transition, the excitation amplitude depends on the Fourier component at its detuning. We sampled the 2.87-GHz output voltage of the \four{} across a $50~\Omega$ termination at 50~GS/s.

\begin{figure}[!ht]
\centering
\includegraphics[width=.96\linewidth]{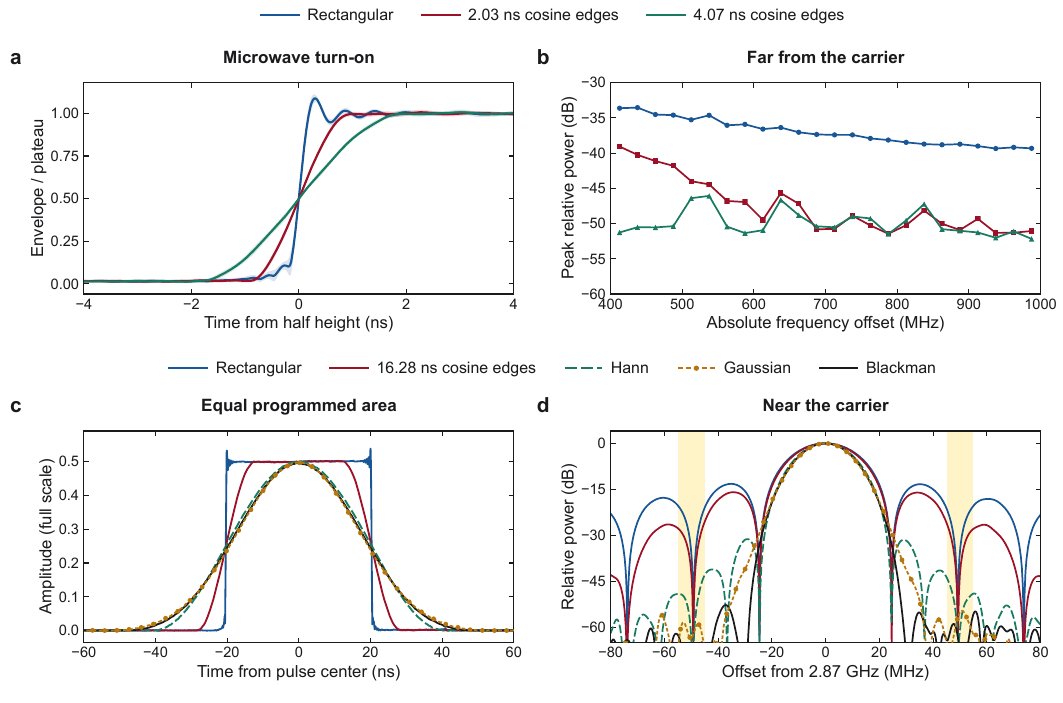}
\caption{Pulse shaping on the \four{}. (a) Mean and one standard deviation of 32 rising edges of a $Y$ pulse in XY8-4 aligned at half height. (b) For each programmed ramp, the mean power spectrum of 32 individual pulses is normalized to its peak. Each point gives the maximum over both sidebands in a 25-MHz bin. (c) Envelopes of equal programmed area, averaged coherently over 128 records per shape. (d) Spectra of the complex averages relative to the rectangular pulse's carrier peak. Shading marks the intervals in Table~\ref{tab:shapes}.}
\label{fig:shapes}
\end{figure}

\paragraph{Pulse edges.}
We extracted the envelope within $\pm1.6$~GHz of the carrier, with a 0.4-GHz cosine taper on each side. For rectangular pulses and raised-cosine ramps of 2.03 and 4.07~ns, the mean 10--90\% rise times were 0.46, 1.18, and 2.40~ns, measured at the first crossing of each threshold. The mean widths at half height remained between 40.63 and 40.75~ns. The peak relative power at absolute offsets of 400--1000~MHz fell from $-33.5$~dB to $-39.1$ and $-46.1$~dB, respectively.

\paragraph{Equal programmed area.}
Each pulse had the programmed area of a 40.69-ns rectangle at half scale and a peak gain limit of 0.5. We aligned the demodulated 400-ns records by the centroid of envelope power and the phase of the complex integral, scaling the mean rectangular plateau to 0.5. The 45--55~MHz offset band includes the 48-MHz tone spacing in Fig.~\ref{fig:other-tones}. At equal programmed area, the Blackman pulse was 2.4 times as long as the rectangle and had about 36~dB less peak spectral power in this band at the electrical output.

\begin{table}[!ht]
\centering
\caption{Programmed pulse duration and peak relative power over $45<|f-f_c|<55$~MHz in Fig.~\ref{fig:shapes}(d), with $f_c=2.87$~GHz.}
\label{tab:shapes}
\small\renewcommand{\arraystretch}{1.08}
\begin{tabular*}{.80\linewidth}{@{\extracolsep{\fill}}lrr@{}}
\toprule
Envelope & Duration (ns) & Peak relative power (dB)\\
\midrule
Rectangular & 40.69 & $-20.3$\\
Flat top, 16.28-ns cosine edges & 56.97 & $-25.6$\\
Hann & 81.38 & $-43.0$\\
Gaussian & 99.69 & $-54.7$\\
Blackman & 97.66 & $-55.9$\\
\bottomrule
\end{tabular*}
\end{table}
\clearpage
\section{Independent envelopes on a shared output}
\label{sec:other-tones}
The ZCU208 and \four{} each used five carriers spaced by 48~MHz about 2870.4~MHz with independent onsets and phases. In frequency order the envelopes were rectangular, Gaussian, flat with cosine edges, Hann, and Blackman. We evaluated the \four{} envelopes by fitting the combined signal and the ZCU208 envelopes by prediction from fixed single-tone calibrations.

\begin{figure}[!ht]
\centering
\includegraphics[width=.879\linewidth]{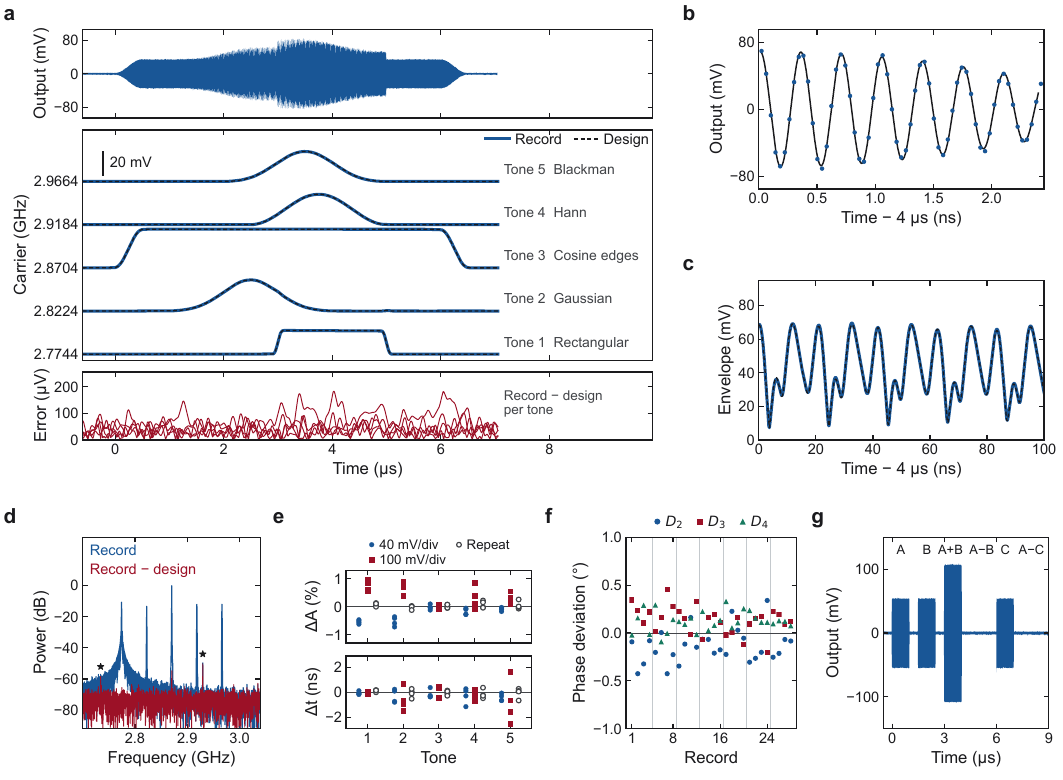}\par
\includegraphics[width=.879\linewidth]{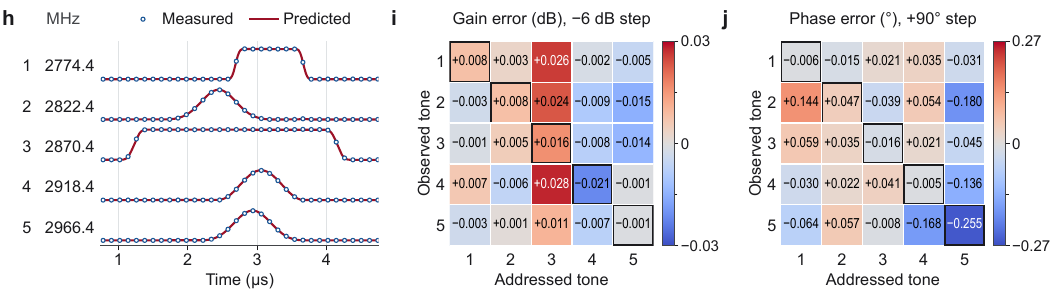}
\caption{(a)--(g) \four{}. (a) Voltage, envelopes, and fit residuals. (b,c) Detail near \us{4}. (d) Spectra with background lines starred. (e) Joint versus isolated playback. Open markers compare joint blocks. (f) Errors $D_2$, $D_3$, and $D_4$ in the second phase differences of adjacent triplets, indexed by the center tone and referenced to the programmed phases. Vertical lines separate seven reloads. (g) A, B, and C are three generators at the same frequency. Signs indicate constructive ($+$) and destructive ($-$) interference. (h)--(j) ZCU208. (h) First joint record. Magnitudes (circles) and predictions (lines) are normalized by each tone's predicted peak. (i,j) Three-block mean errors for $-6$~dB and $+90^\circ$ steps. Columns identify addressed tones and rows show responses. Boxes mark deviations from quantized commands.}
\label{fig:other-tones}
\end{figure}

On the \four{}, peak gains summed to unity. We sampled at 25~GS/s, corrected timing from the center tone and fitted each gain, phase, and delay. After 250-ns Blackman filtering, rms residuals above half the programmed height were 0.12\%--0.36\% of fitted peaks at 40~mV/div. Excluding $\pm3$~MHz around carriers and $\pm1$~MHz around instrument lines, the largest residual over 2.70--3.04~GHz lay 62.8~dB below the strongest tone. In (g), in-phase amplitudes were 0.9994--1.0010 times the sum of isolated amplitudes. Antiphase suppression was at least 64~dB relative to one pulse.

With the single-tone calibration held fixed on the ZCU208, the pooled rms envelope error was 0.596\% (Sec.~\ref{sec:extra}). The largest absolute mean errors on the addressed tones were 0.0214~dB and \dg{0.255}. Advancing tone~3 by \dg{90} raised tone~4 by 0.0416~dB (0.480\%) on average. The residual spectral line followed $2f_3-f_2$.

\clearpage
\section{Envelope timing and phase across outputs}
\label{sec:other-timing}
Equal carrier phases can coexist with envelope delays of several carrier periods. For a continuously evolving carrier at frequency $f$, the voltage at the measurement plane is
\[
v_j(t)=A_j(t-\tau_j)\cos[2\pi f(t-t_0)+\phi_j],
\]
where $t_0$ is the common reset time and $\phi_j$ includes the path phase. Changing $\tau_j$ alone moves the envelope without changing the phase at a fixed time.

\begin{figure}[!ht]
\centering
\includegraphics[width=.58\linewidth]{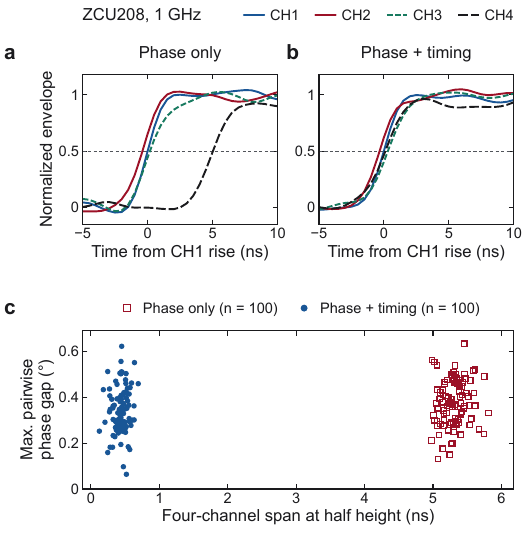}
\caption{Four ZCU208 converter tiles at 1~GHz. (a,b) Normalized envelopes in the first record with phase correction alone and with both phase and timing corrections, respectively. Time is relative to the half-height crossing of channel~1. (c) Largest absolute phase difference among the six pairs versus the span of the four half-height crossings. Each point represents one reload. Open squares and filled circles denote the settings in (a) and (b), respectively.}
\label{fig:other-timing}
\end{figure}

\paragraph{Four converter tiles.}
With the calibrated phases fixed, we advanced only the fourth envelope by 4.883~ns (Sec.~\ref{sec:phases}). The span of the half-height crossings decreased in all 50 paired blocks, from $5.305\pm0.177$ to $0.439\pm0.103$~ns overall (mean $\pm$ sample standard deviation, 100 records per setting). The largest absolute phase difference over all pairs and records was \dg{0.633} with phase correction alone and \dg{0.622} after adding the timing correction.

\paragraph{Interboard delay and phase.}
Delay and phase differences are defined as \four{} minus ZCU216, including the cables. Arrival is the first half-height crossing of RF power averaged over one carrier cycle. In Fig.~7 a single trigger started 100 bursts of \us{100} spaced 2~s apart. The mean delay was $+49.63$~ns. Nine ZCU216 bursts showed a turn-on transient and a shift in the crossing of nearly 5~ns. After adding 48.828~ns to the ZCU216, we measured both quantities in a separate train of 12 bursts over 22~s. The delay was $-0.281\pm0.030$~ns and the 100-MHz phase difference was $28.78^\circ\pm0.079^\circ$ (mean $\pm$ rms spread). Subtracting the added delay from the original mean gives $+0.80$~ns, 1.08~ns above the compensated mean.

We measured the 100-MHz phase difference $\Delta\phi_i$ in the steady part of each burst and computed the circular mean and wrapped rms spread separately for each pulse train as in Section~IV of the main text. The continuous-wave trace in Fig.~7(b) contains 100 samples from one run after separate software starts of the two boards. Its circular mean was \dg{74.66} and its rms spread was about \dg{0.095}. The continuous-wave and pulsed measurements differed in duration and start method.

In a separate experiment with local ZCU216 start alignment enabled, we took one phase difference per independent software start. The mean resultant length $\bigl|\sum_i e^{\mathrm{i}\Delta\phi_i}\bigr|/N=0.085$ over $N=100$ starts indicates weak concentration across starts.

\clearpage
\section{Electrical reconstruction of spin-control drives on the \four{}}
\label{sec:other-drives}
\begin{figure}[!ht]
\centering
\includegraphics[width=.99\linewidth]{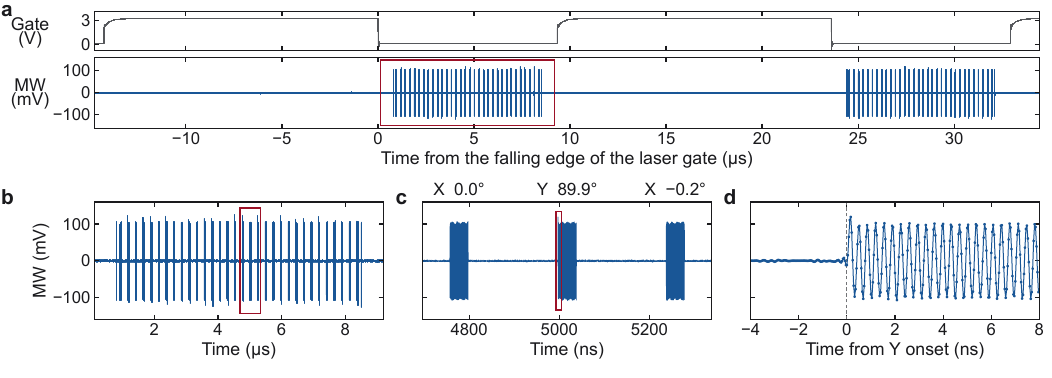}\par\smallskip
\includegraphics[width=.99\linewidth]{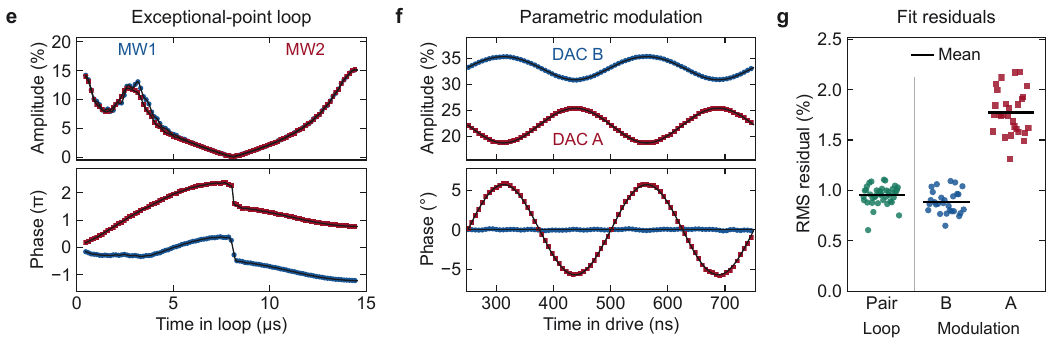}
\caption{Electrical waveforms on the \four{}. (a)--(d) Separate acquisitions of the same XY8-4 sequence at 2.87~GHz. Boxes identify one 34-pulse block, three refocusing pulses, and the onset of the $Y$ pulse. The gray trace is the laser gate. The sample interval is 40~ps. (e) Two microwave drives (MW1 and MW2) for hyperfine transitions on a shared output. (f) Two periods of independent modulation on DAC~B at 1498~MHz and DAC~A at 3000~MHz. Colored points show measurements and black curves the programmed envelopes. (g) Normalized rms residuals after fitting gain, delay, and frequency offset. Pair denotes (e), and B and A denote (f). Points are individual records and bars are means.}
\label{fig:other-drives}
\end{figure}

Figure~\ref{fig:other-drives} shows electrical measurements without a spin sample. Panels (a)--(d) resolve the relative rotation axes. The two drives in (e) share one precomputed waveform on a single output, whereas (f) uses independent envelopes on separate outputs. Panel (g) gives residuals after fitting each record as described in Sec.~\ref{sec:shape}.

The \href{https://doi.org/10.1016/0022-2364(90)90331-3}{XY8 sequence of Gullion \emph{et al.}} repeats the axes $XYXYYXYX$ four times between two $\pi/2$ pulses here. After time-base correction, three consecutive refocusing pulses had relative phases of $0^\circ$, $89.9^\circ$, and $-0.2^\circ$ (Sec.~\ref{sec:shape}).

For \href{https://doi.org/10.1103/PhysRevLett.126.170506}{exceptional-point encircling (Liu \emph{et al.})}, two fields separated by 2.16~MHz address two $^{14}$N hyperfine components of the $m_s=0\leftrightarrow -1$ transition. We encoded both fields in a \href{https://doi.org/10.1109/TMTT.2023.3297364}{single composite waveform (Babenko \emph{et al.})} on a 1470-MHz carrier. The \us{15} waveform exceeded the native \us{8.33} memory duration, so we joined three successive segments on one output.

For the \href{https://doi.org/10.1126/science.abe6437}{two-transition protocol of Chen \emph{et al.}}, the state coupled to $|0\rangle$ is proportional to $\Omega_+(t)|{+1}\rangle+\Omega_-(t)|{-1}\rangle$, where $\hbar\Omega_\pm(t)/2=\langle{\pm1}|H(t)|0\rangle$ in the rotating frame. Independent envelopes allow their ratio to vary. We shifted the upper carrier from 4242 to 3000~MHz without changing the modulation. Panel~(f) shows the independently modulated envelopes.

Two paths that flip an electron and a nucleus in opposite orders accumulate a relative phase $\Phi$ (Sec.~\ref{sec:phases}). A mismatch $\Delta f=(f_{e2}-f_{e1})-(f_{n0}-f_{n1})$ gives a drift of $2\pi\Delta f$ per second. One frequency step would accumulate a full turn in 0.546~s. The \href{https://doi.org/10.1038/s41565-025-01913-4}{six-field protocol of Wang \emph{et al.}} requires two frequency loops to close (Fig.~\ref{fig:six}).